# Localized Majorana spintronics in the topological superconductor Fe(Te,Se)

**Authors:** Hanbin Deng[1]*, Wei Song[1]*, Fazhi Yang[2]*, Zhongyi Zhang[3]*, Ruidan Zhong[4], Desheng Wu[5], Jia Yu[5], Ruoxing Liao[1], Qianming Wang[1], Zhiyuan Wang[1], Guowei Liu[5], Chao Yan[1], Muwei Gao[1], Xiaoyu Yan[1], Hailang Qin[5], Han Ge[1,5], Peng Zhang[6,7], Quanxin Hu[4,8], Junxue Li[1,5], Ziqiang Wang[9], Hong Ding[4], Xianxin Wu[10], Qikun Xue[1,5], Jia-Xin Yin[1,5#]

**Affiliations:**

[1]State Key Laboratory of Quantum Functional Materials, Department of Physics, Guangdong Provincial Key Laboratory of Advanced Thermoelectric Materials and Device Physics, Guangdong Provincial Key Laboratory of Topological Matter and Guangdong Basic Research Center of Excellence for Quantum Science, Southern University of Science and Technology, Shenzhen, China.

[2]Department of Physics, City University of Hong Kong, Hong Kong, China.

[3]Department of Physics, Hong Kong University of Science and Technology, Hong Kong, China.

[4]State Key Laboratory of Micro-nano Engineering Science, Tsung-Dao Lee Institute & School of Physics and Astronomy, Shanghai Jiao Tong University, Shanghai, China.

[5]Quantum Science Center of Guangdong-Hong Kong-Macao Greater Bay Area, Shenzhen, China.

[6]School of Physics and National Laboratory of Solid State Microstructures, Nanjing University, Nanjing, China.

[7]Collaborative Innovation Center for Advanced Microstructures, Nanjing, China.

[8]Department of Physics, College of Physical Science and Technology, Xiamen University, Xiamen, China.

[9]Department of Physics, Boston College, Chestnut Hill, MA, USA.

[10]CAS Key Laboratory of Theoretical Physics, Institute of Theoretical Physics, Chinese Academy of Sciences, Beijing, China.

*These authors contributed equally: Hanbin Deng, Wei Song, Fazhi Yang, Zhongyi Zhang. #e-mail: yinjx@sustech.edu.cn

**In topological superconductors, Majorana zero modes are predicted to exhibit spin polarization—a hallmark property that distinguishes them from non-topological states. However, experimental confirmation in quantum materials remains challenging. Here, we report the detection of hysteretic spin polarization of the Majorana zero mode in a bulk topological superconductor. We study the zero mode realized in a quantum anomalous vortex induced by an interstitial Fe impurity in the iron-based superconductor $FeTe_{0.55}Se_{0.45}$ with superconducting topological surface states. In our scanning tunnelling microscopy measurements, we observe pronounced spin polarization of the zero mode and resolve its distinct response to magnetic-field sweeps at atomic scale. The mode exhibits hysteresis, characterized by bistable spin polarization and a finite coercive field, and forms a butterfly-shaped hysteresis loop when probed with a ferromagnetic tip. This hysteresis is further confirmed using an antiferromagnetic tip, which reveals a single hysteresis loop exhibiting exchange bias. The loop polarity and exchange bias can be simultaneously switched by tuning the tip magnetization. Our findings provide evidence for Majorana zero modes and demonstrate their controllable memory bistability for atomic-scale spintronics in topological superconductors.**

Majorana zero modes (MZMs) can emerge as non-Abelian anyons in topological superconductors[1-3]. Over the past two decades, MZMs have been reported in several condensed-matter systems[4-8], including iron-based superconductors as a promising high-temperature platform. In initial studies, a robust zero-energy bound state (ZBS) was observed[9] at interstitial Fe impurities in $FeTe_{0.55}Se_{0.45}$. Its robustness against high magnetic fields differs from that of the Yu-Shiba-Rusinov (YSR) states[10-13] but closely resembles that of MZMs. It inspired the discovery of topological surface state[14,15] and vortex MZMs[16-21] in iron-based superconductors, and was subsequently identified as a pure MZM bound to a quantum anomalous vortex nucleated by interstitial Fe impurities in zero magnetic field[22]. Compared with a conventional vortex-free YSR state, the energy of the quantum anomalous vortex is lowered, owing to strong spin-orbit coupling relative to a small Fermi energy[15,21]. Here, the role of the magnetic field is played by the exchange coupling of the spin and orbital moments of interstitials located at the $C_4$-symmetrical site. The interplay between the vortex and superconducting topological surface states can produce a pure MZM[16,17,22]. The quantum anomalous vortex induced by magnetic interstitials has been confirmed by scanning superconducting quantum interference device (SQUID) microscopy[23], spontaneous Nernst effect[24], and the repeated observations of field-robust ZBS with identical spectral shapes at both the magnetic interstitials and magnetic vortex cores[9,16-21,25-28]. Together, these developments suggest the realization of high-temperature, field-free, pure MZMs.

Recently, spin polarization has been proposed as the direct spectroscopic evidence[4-8,29-37] for MZMs, distinguishing them from trivial modes such as Andreev bound states and YSR states. However, the spin polarization of MZMs in bulk topological superconductors remains elusive due to experimental challenges such as vortex creep. The proposed MZM in the quantum anomalous vortex induced by magnetic interstitials presents an advantageous platform, free from the vortex creep. Therefore, it is highly desirable to measure its spin-polarization to provide support for its Majorana nature and to explore emergent Majorana spintronic behaviors. As the localized MZM decays rapidly spatially, even a slight drift of the tip during magnetic-field ramping could result in artificial spin contrast. Hence, atomic-scale spin mapping[34,38] is required. Moreover, hysteresis-loop measurements are critically lacking, and the coercive field of the spin-polarized MZM, if present, remains undetermined. Addressing these challenges requires the combination of ultralow temperature, high energy and spatial resolution, high spin contrast, and ultrahigh tip stability during time-consuming hysteresis-loop measurements.

In this work, we measure the robust ZBS at an interstitial Fe impurity in $FeTe_{0.55}Se_{0.45}$ using spin-polarized (magnetic) scanning tunneling microscopy tips. A schematic of the spin-polarized measurement of this candidate MZM is shown in Fig. 1**a**. We first outline the underlying measurement principle. For a zero-energy YSR state (a pair of oppositely spin-polarized states that accidentally occur at zero-energy), measuring the ZBS with the tip spin polarized in opposite directions yields no contrast (Fig. 1**b**). In contrast, for an MZM, the measured ZBS is enhanced (suppressed) when the tip spin aligns (anti-aligns) with the MZM spin polarization (Fig. 1**c**). In previous measurements[32,34-37], researchers typically assumed that the MZM spin either remains fixed or follows the external field direction. However, we find that in our case the MZM spin exhibits a sizable coercive field, enabling additional control of its spin state. Using a soft ferromagnetic Ni tip, whose spin direction follows the applied field direction, we expect the ZBS to exhibit a history-dependent, butterfly-shaped hysteresis loop as the field is swept (Fig. 1**d**). When the field is ramped from one direction to the other, the tip spin first reverses, becoming anti-aligned with the MZM spin polarization and causing the measured peak intensity to drop. Upon further increasing the field, the MZM spin polarization switches to align with the tip spin, and the measured peak intensity recovers. Using an antiferromagnetic Cr tip whose spin does not flip with the field, we expect to detect a single hysteresis loop governed by the MZM spin polarization (Fig. 1**e**). The ferromagnetic tip provides stronger spin-polarization contrast, whereas the antiferromagnetic tip yields a simpler hysteresis loop; together, these measurements are complementary.

We study optimally doped $FeTe_{0.55}Se_{0.45}$ with a superconducting transition temperature $T_C$ = 14.5K. In our scanning tunneling microscopy (STM) measurement, the lattice temperature is 280mK, achieved using a $He^3$-based refrigerator, and the electronic temperature is estimated to be 310mK (Extended Data Fig. 1). Dilute interstitial Fe impurities (~ 0.01%) are present on the surface after cryogenic cleaving (Extended Data Fig. 2). The applied magnetic field during our spin polarized measurement is up to 1.5T, which is much lower than the upper critical field (typically exceeding 40T) of the sample at our base temperature. We first perform measurements using a soft ferromagnetic Ni tip (Extended Data Figs. 3 and 4), whose spin direction follows the applied magnetic field, as characterized by the step-like magnetization curve shown in Fig. 2**a**. In tunneling measurements conducted at lower temperature and atomic scale, the magnetization response at the tip apex can appear sharper. The field-robust ZBS occurs at interstitial sites with a statistical probability similar to that observed in vortices for samples from the same source[18,27]. The origin of this limited occurrence remains an open question, but it is currently understood as being limited by the topological regions on the surface of the intrinsic alloyed sample and by many interstitials residing slightly off the $C_4$-symmetric site[18,27] (Extended Data Fig. 5). In this work, we focus on these $C_4$-symmetrical interstitials that host a ZBS and study their spin-polarization behavior with a magnetic field applied perpendicular to the surface. We also avoid excessively reducing the tip-sample distance, which may induce additional transitions, a conductance-potential-induced drift of the bias voltage, and negative conductance, the underlying mechanism of which remains debated[25,27,39].

Each interstitial Fe impurity hosting a ZBS resides at the center of four neighboring Te/Se atoms[9,40] (Fig. 2**b**). Figure 2**c** shows the topography of such an impurity acquired using the Ni tip, demonstrating that the impurity is located in the middle of four surface Te/Se atoms (Fig. 2**c** inset) and that it is associated with a sharp ZBS (Figs. 2**d** and **e**). Its spatially nonsplitting feature is consistent with the previous observation[9] of robust ZBSs at interstitials, but differs from the spatially dispersing YSR states found at unknown impurities buried beneath the surface and lacking topographic signatures[41]. The additional feature near $\pm$1meV may originate from Caroli-de-Gennes-Matricon (CdGM) states of the anomalous vortex core, as suggested by an earlier study[27]. We confirm that this ZBS disappears completely above $T_C$ (Fig. 2**f**). We then polarize the system using a +1.5T magnetic field and measure the $dI/dV$ spectrum at this impurity at $\pm$20mT, and the spectra show no detectable difference (Fig. 2**f**). This result indicates that any normal-state spin-polarization contribution is compensated by the tip setpoint for the low-energy spectrum, a prerequisite for resolving the additional MZM spin polarization associated with topological superconductivity[7,34,37].

We perform spin-polarized measurements of the ZBS at 0.3K. The system is polarized using a +1.5T magnetic field, and the ZBS is measured at $\pm$20mT in Fig. 2**g**. The data acquired at +20mT show a stronger ZBS, consistent with the atomic-scale zero-energy maps $g(E=0,\boldsymbol{r})$ in Fig. 2**h**. The spin-contrast signal, defined as polarization-rate map $P(\boldsymbol{r}) = [g(E=0, \boldsymbol{r}, +20\text{mT})-g(E=0, \boldsymbol{r}, -20\text{mT})]/[g(E=0, r, +20\text{mT})+g(E=0, \boldsymbol{r}, -20\text{mT})]$ is localized near the impurity. Because the tip spin follows the magnetic field, the observed spin contrast suggests a coercive field associated with the MZM that exceeds 20mT but is smaller than 1.5T. The spin polarization of the candidate CdGM state[27] at ±1meV is very weak, consistent with its doubly degenerate nature. When the system is polarized using a -1.5T field, the ZBS measured at ±20mT exhibits reversed contrast, with a stronger signal at −20mT (Fig. 2**i**). This behavior is consistent with the atomic-scale spin mapping shown in Fig. 2**j**. The measured spin polarization rate of ≈ 38% exceeds values reported for other MZM platforms probed using ferromagnetic tips (Fig. 2**k**). We also note that, owing to the coexistence of majority- and minority-spin channels in the ferromagnetic tip, $P$ actually has an upper limit ≈46% (45%), as set by the polarization rate[42] of polycrystalline Ni (Fe). In this sense, the observed value indicates near-maximal spin polarization, consistent with the proposed pristine MZM character[22].

Having established its strong spin polarization, we further investigate the dynamics of spin polarization switching of the ZBS by performing atomic-scale spin mapping while progressively sweeping the magnetic field (Fig. 3**a**). These maps show that, when sweeping the field from -400mT to 400mT, the ZBS intensity begins to decrease near 0mT, consistent with the reversal of the Ni tip spin. Upon further increasing the field, the ZBS reaches a minimum at 20mT and recovers near 200mT, suggesting a characteristic switching field for the MZM spin polarization—likely locked to the Fe moment—on the order of 100mT. A similar behavior is observed when the sweep direction is reversed. From these maps, we extract the ZBS intensity as a function of the applied magnetic field, as shown in Fig. 3**b**. The resulting curve exhibits a butterfly-shaped hysteresis loop. Such field-cycling measurements benefit from the spatially pinned quantum anomalous vortex, in contrast to field-induced vortices that generically creep between reversed fields (Extended Data Fig. 7).

The hysteresis loop contains two branches acquired by sweeping the magnetic field in opposite directions. We perform branch-exchange symmetrization to obtain the symmetrized loop shown in Fig. 3**c**. To illustrate the underlying spin-flip process, we introduce a heuristic simulation using hyperbolic-tangent functions[43]. We assume a step-like tip magnetization curve, $\mathbf{M}_{\text{Tip}}(B) = \tanh(B/\alpha)$, and an MZM magnetization curve, $\mathbf{M}_{\text{MZM}}(B) = \tanh[(B \pm \text{B}_{\text{MZM}})/\beta]$ (insets of Fig. 3**c**), where $\alpha$ and $\beta$ set their transition sharpness and $\text{B}_{\text{MZM}}$ denotes the characteristic switching field of the MZM spin. The product $\mathbf{M}_{\text{Tip}} \cdot \mathbf{M}_{\text{MZM}}$ produces a butterfly-shaped curve consistent with the symmetrized data, yielding $\alpha = +10\text{mT}$, $\beta = +82.5\text{mT}$, and $\text{B}_{\text{MZM}} = +60\text{mT}$ from this heuristic fit. The observation of a coercive field for the MZM spin polarization underscores the necessity of hysteretic spin mapping in spin-polarized measurements: if a hard ferromagnetic tip were used to probe this MZM spin at ±20mT after polarizing the system with +1.5T, no spin contrast would have been detected as 20mT cannot flip either spin, which can be potentially mistakenly regarded as evidence for YSR states.

To further examine the hysteretic behavior of the MZM, we perform spin-polarized measurements using an antiferromagnetic Cr tip (Extended Data Figs. 3 and 4), whose spin does not reverse under the applied field. Figure 4**a** shows the magnetization curve of the bulk Cr tip, which exhibits a negligible net magnetization, consistent with its antiferromagnetic nature. Figure 4**b** shows the topography of another interstitial Fe impurity acquired using the Cr tip. The ZBS is measured at 0T after applying magnetic fields of ±1.5T, respectively (Fig. 4**c**). The ZBS measured at 0T after polarizing the MZM with -1.5T is stronger, suggesting a fixed downward orientation of the tip spin. We then perform atomic-scale spin mapping while progressively sweeping the magnetic field (Fig. 4**d**); the extracted ZBS intensity yields a single hysteresis loop, in which low (high) intensity corresponds to anti-aligned (aligned) spin configuration.

Because the tip is antiferromagnetically ordered, the tip apex can be engineered to adopt different spin orientations. After retracting the tip from the Fe impurity, we apply a 0.4 V voltage pulse to transfer tip atoms onto the sample surface (Fig. 4**e**). This procedure allows the tip-apex spin to adopt an upward orientation after several attempts. The same impurity is then remeasured (Figs. 4**f** and **g**), showing that the measured spin contrast of the ZBS is reversed. We then perform atomic-scale spin mapping while progressively sweeping the magnetic field, yielding a single hysteresis loop (Fig. 4**h**). Compared with the loop in Fig. 4**d** measured for the same impurity, the new loop exhibits opposite polarity (data at the positive fields have higher intensities).

As indicated by the dashed lines in Figs. 4**d** and **h**, the center of the hysteresis loop in both cases is shifted by ≈100mT from zero-field, but towards opposite field directions. This phenomenon is analogous to the exchange bias in ferromagnet/antiferromagnet heterostructures[44], which is typically associated with the pinning of the ferromagnetic magnetization by interfacial moments in the neighboring antiferromagnet via exchange coupling. Within this framework, the tip spin exerts a local torque on the sample via exchange interaction, such that a larger (smaller) magnetic field is required to reverse (align) the sample’s spin relative to the tip orientation. When the field is swept to switch the MZM spin from anti-aligned to aligned relative to the tip, the midpoint of this transition occurs consistently near ±100mT for all three loops in Fig. 3**b**, Fig. 4**d**, and Fig. 4**h**. Taking the exchange bias to be ≈100mT, we estimate the intrinsic coercive field of MZM to be ≈200mT. Moreover, because the exchange interaction from the tip is local, the tip-controlled exchange-bias shift supports the local nature of the emergent ferromagnetism, bearing similarities to single-atom magnets[45] whose hysteresis can arise from local magnetic anisotropy. Overall, the hysteresis loops obtained using both ferromagnetic and antiferromagnetic tips collectively indicate a strongly spin-polarized MZM with history-dependent bistable switching behaviors.

The observation of a robust ZBS played an important role in initiating studies of topological properties of iron-based superconductors[6,46,47] and, after more than a decade, we now provide spin-polarization support[4-8,29-37] for its Majorana interpretation. This MZM forms at the center of the quantum anomalous vortex nucleated at an interstitial Fe impurity[9,14,18,22-24]. The spin polarization of the MZM arises from the superconducting Dirac surface state, which features spin-momentum locking as supported by photoemission[15] (Extended Data Fig. 8); moreover, the zero-angular-momentum component at the vortex core contains a single spin species[30-33]. The MZM spin-polarization thus only occurs in the superconducting state. Its spin direction is tied to the local moment of the interstitial Fe impurity, which nucleates the quantum anomalous vortex through spin-orbit exchange coupling[22]. The hysteresis of the MZM spin polarization therefore originates from bistability of the local Fe impurity moment, which is highly unexpected (Extended Data Figs. 9 and 10). Spin-polarized neutron scattering reveals that the interstitial moment points out of the plane and is surrounded by magnetic clusters in the underlying Fe lattice with spin fluctuations[40,48]. Such magnetic correlations, together with protection by the hard superconducting gap against relaxation via quasiparticles, may be key to this bistability. These interstitial moments may also polarize surrounding itinerant electrons, leading to collective phenomena detectable beyond STM. Photoemission, Kerr, device-transport, and muon spin resonance measurements in this material have reported time-reversal-symmetry-breaking superconductivity[49-53], whose microscopic origin remains an open question. The local ferromagnetism uncovered here provides fresh insight and highlights its intertwinement with the MZM and topological superconductivity.

In summary, we provide spin-polarization evidence for the MZM in a topological iron-based superconductor. These spin-polarized results not only distinguish MZMs from trivial states in a bulk topological superconductor for the first time, but also reveal pronounced spin polarization with controllable bistability, enabling atomic-scale spintronics phenomena such as a butterfly-shaped hysteresis loop and tip-controlled exchange bias. These phenomena connect to a wide range of observations[9,15,18,23,24,40,48-53] reported using advanced spectroscopic, scattering, and transport techniques, and cannot be directly derived from existing experiments. Our findings collectively establish this platform as a promising system for exploring the interplay between topology, superconductivity, and spin dynamics, offering new avenues for quantum control. The hysteretic spin-mapping methodology developed here provides a pathway for exploring atomic-scale Majorana spintronics in superconductors with non-Abelian topological excitations. It has not escaped our attention that the bistable spin polarization of the MZM naturally realizes the 0/1 state (Bit), and future work towards Majorana quantum information may require extending the experiment to parity measurements with spin-polarized electrical controls.

## Acknowledgements

We acknowledge the Synergetic Extreme Condition User Facility (SECUF). We thank S. Pan, F.-C. Zhang, X. Dai, T. Neupert, B. M. Andersen, X. Hu, Q. Wang and L. Hu for helpful discussions.

## Funding Statement

We acknowledge support from the National Key R&D Program of China (grant numbers 2023YFA1407300, 2023YFF0718403, 2025YFA1411500, 2022YFA1402702 and 2025YFA1411302), the National Natural Science Foundation of China (grant numbers 12374060, 12534003, 12374111, 12134018, 12334008, 12374148, 12274209, and 12488101), the Guangdong Major Project of Basic Research (grant number 2026B0303000004), the Shenzhen Science and Technology Program (grant number KQTD20240729102026004), the Guangdong Provincial Quantum Science Strategic Initiative (grant numbers GDZX2401001, GDZX2501001, GDZX2501002, GDZX2301004, and GDZX2601011), the Guangdong Provincial Key Laboratory of Advanced Thermoelectric Materials and Device Physics (grant number 2024B1212010001), the Guangdong Provincial Key Laboratory of Topological Matter (grant number 2026B1212010004), the Young Scientists Fund of the National Natural Science Foundation of China (grant numbers 12504162, 12622424 and 12604227), fellowship awards from the Research Grants Council of Hong Kong (project number CityU JRFS2627-1S12), US Department of Energy Grant Number DE-FG02-99ER45747, Research Start-up Funding of the Quantum Science Center (grant number QD2301005), the Research Grants Council of Hong Kong General Research Fund (grant number 14301725) and New Cornerstone Science Foundation (Grant No. 23H010801236).

## Author contributions

H. Deng, W.S., F.Y., R.L., Q.W., Zhiyuan Wang and G.L. conducted the STM experiments in consultation with J-X.Y. Z.Z., Ziqiang Wang and X.W. contributed to the theoretical understanding. W.S. and C.Y. fabricated and calibrated the spin-polarized tips. R.Z., D.W. and J.Y. synthesized samples. M.G., X.Y., H.Q., H.G., Q.H. and J.L. contributed to calibrating the resolution of the instrument. P.Z. performed the angle-resolved photoemission spectroscopy measurements. H. Deng, H. Ding, W.S., Q.X. and J-X.Y. performed the data analysis and figure development and wrote the paper with contributions from all authors. J-X.Y. supervised the project.

**Correspondence and requests for materials** should be addressed to J.-X.Y.

## Competing interests

The authors declare no competing interests.

# Figure captions

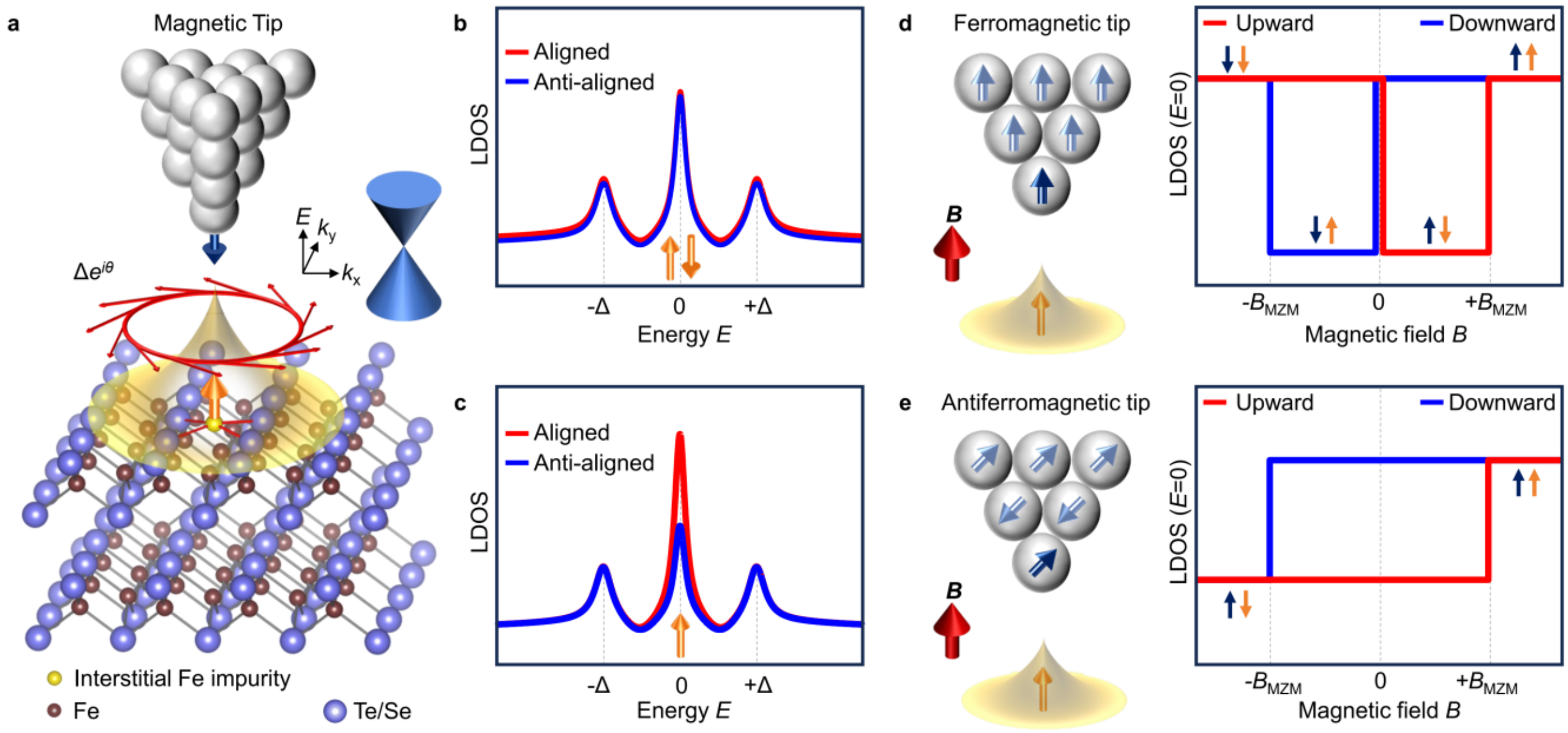

**Figure 1 Distinguishing trivial states and Majorana zero modes using hysteretic spin mapping.** **a,** Schematic illustration of spin-polarized tunneling between a magnetic tip and an MZM in a quantum anomalous vortex nucleated at an interstitial Fe impurity in the $FeTe_{0.55}Se_{0.45}$, which hosts a topological Dirac surface state. **b,** Schematic illustrating the absence of a spin-polarized tunneling signal for a zero-energy YSR state (topologically trivial). The zero-energy YSR state contains both spin-up and spin-down components, resulting in zero net spin polarization. **c,** Schematic illustrating a spin-polarized tunneling signal for a Majorana zero-mode (MZM). The ZBS signal is enhanced (suppressed) when the tip spin aligns (is anti-aligned) with the MZM spin polarization. **d,** Left panel: spin-polarized measurement of an MZM using a soft ferromagnetic tip under an external magnetic field. Right panel: expected butterfly-shaped hysteresis loop of the measured MZM intensity. As the magnetic field is swept, the MZM spin polarization and the tip spin reverse at different fields. **e,** Left panel: spin-polarized measurement of an MZM using an antiferromagnetic tip under an external magnetic field. Right panel: expected single hysteresis loop for the measured MZM intensity. As the magnetic field is swept, the MZM spin polarization reverses, whereas the tip spin orientation remains fixed (upward).

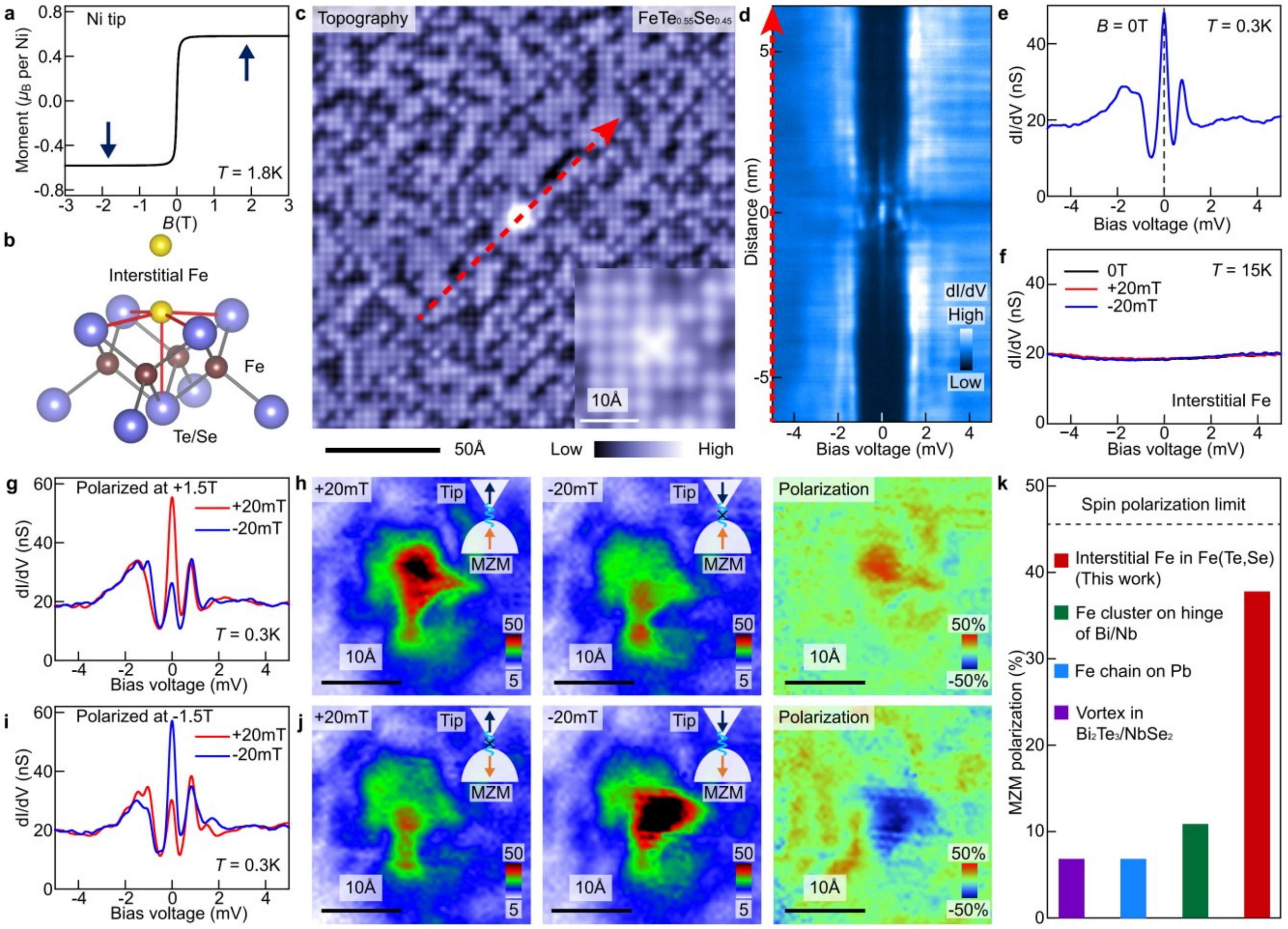

**Figure 2 Strong spin polarization of the MZM measured using a soft ferromagnetic tip. a,** Magnetization curve of the bulk Ni tip, showing that the tip spin follows the applied magnetic field. **b,** Crystal-structure illustration of an interstitial Fe impurity. **c,** Topography of an interstitial Fe impurity in Fe(Te,Se) imaged using a Ni tip. The inset shows a magnified view of the impurity. Data were taken with a bias voltage $V$ = -100mV and a tunneling current $I$ = 0.1nA. **d,** Intensity plot of tunneling spectra acquired along the line indicated in **c**, showing the spatially robust ZBS ($V$ = -10mV, $I$ = 0.2nA, and lock-in modulation voltage $V_m$ = 0.1mV). **e,** Tunneling spectrum acquired at the impurity showing the sharp ZBS ($V$ = -10mV, $I$ = 0.2nA, $V_m$ = 0.1mV). **f,** Tunneling spectra acquired at the impurity at 0T and ±20mT, at a temperature just above $T_C$, after applying a +1.5T field ($V$ = -10mV, $I$ = 0.2nA, $V_m$ = 0.1mV). **g,** Tunneling spectra acquired at the impurity center under ±20mT after applying a +1.5T field ($V$ = -10mV, $I$ = 0.2nA, $V_m$ = 0.1mV). **h,** Left two panels: zero-energy maps acquired at +20mT and -20mT ($V$ = -10mV, $I$ = 0.2nA, $V_m$ = 0.1mV), with insets illustrating the corresponding spin-alignment configurations. Right panel: polarization map defined as $P(\boldsymbol{r})=[g(E=0, \boldsymbol{r}, +20\text{mT})-g(E=0, \boldsymbol{r}, -20\text{mT})]/[g(E=0, r, +20\text{mT})+g(E=0, \boldsymbol{r}, -20\text{mT})]$. **i,** Tunneling spectra acquired at the impurity center under ±20mT after applying a -1.5T field ($V$ = -10mV, $I$ = 0.2nA, $V_m$ = 0.1mV). **j,** Left two panels: zero-energy maps acquired at +20mT and -20mT ($V$ = -10mV, $I$ = 0.2nA, $V_m$ = 0.1mV), with insets illustrating the corresponding spin-alignment configurations. Right panel: corresponding polarization map. **k,** Comparison of the spin-polarization signals reported for various MZM platforms using ferromagnetic tip probes. The dashed line indicates the spin-polarization limit of the Ni tip.

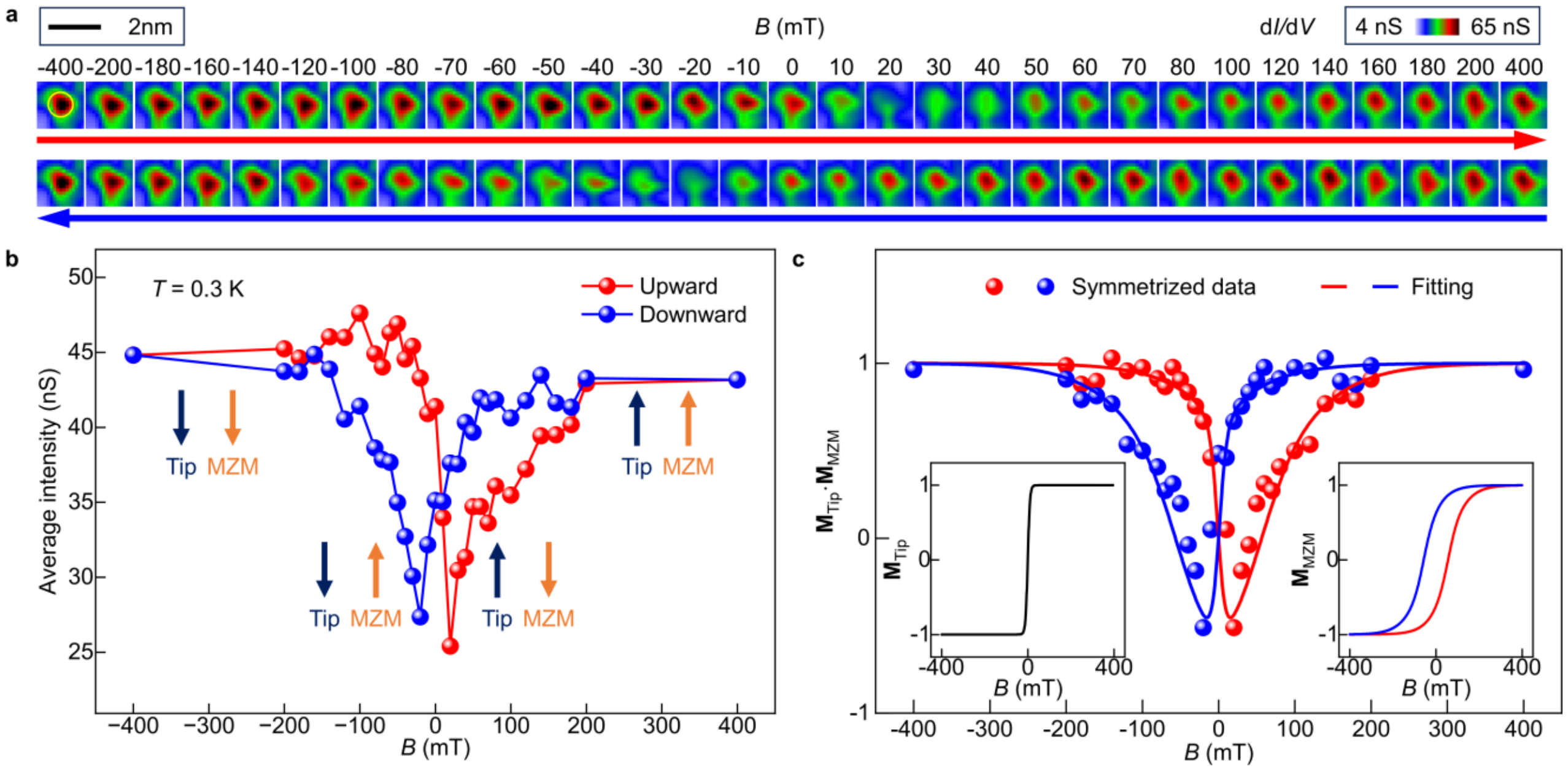

**Figure 3. Butterfly-shaped loop revealed by hysteretic spin mapping. a,** Sequence of zero-energy maps acquired at the same interstitial Fe impurity while sweeping the magnetic field forward (top row) and backward (bottom row). Data were taken with $V$ = -10mV, $I$ = 0.2nA, $V_{\mathrm{m}}$ = 0.1mV. **b,** Butterfly-shaped hysteresis loop of the ZBS intensity obtained during forward and backward magnetic-field sweeps. The data are obtained by averaging the central intensity of the maps in **a** (marked by the circle). Insets illustrate the relative spin alignment between the tip and the MZM and the corresponding spin configurations during the field sweep. **c,** Heuristic fit to the symmetrized butterfly-loop data. Magnetization curves $\mathbf{M}_{\mathbf{Tip}}$ (left inset) and $\mathbf{M}_{\mathbf{MZM}}$ (right inset) are considered, and their product $\mathbf{M}_{\mathbf{Tip}} \cdot \mathbf{M}_{\mathbf{MZM}}$ reproduces the butterfly-shaped hysteresis loop.

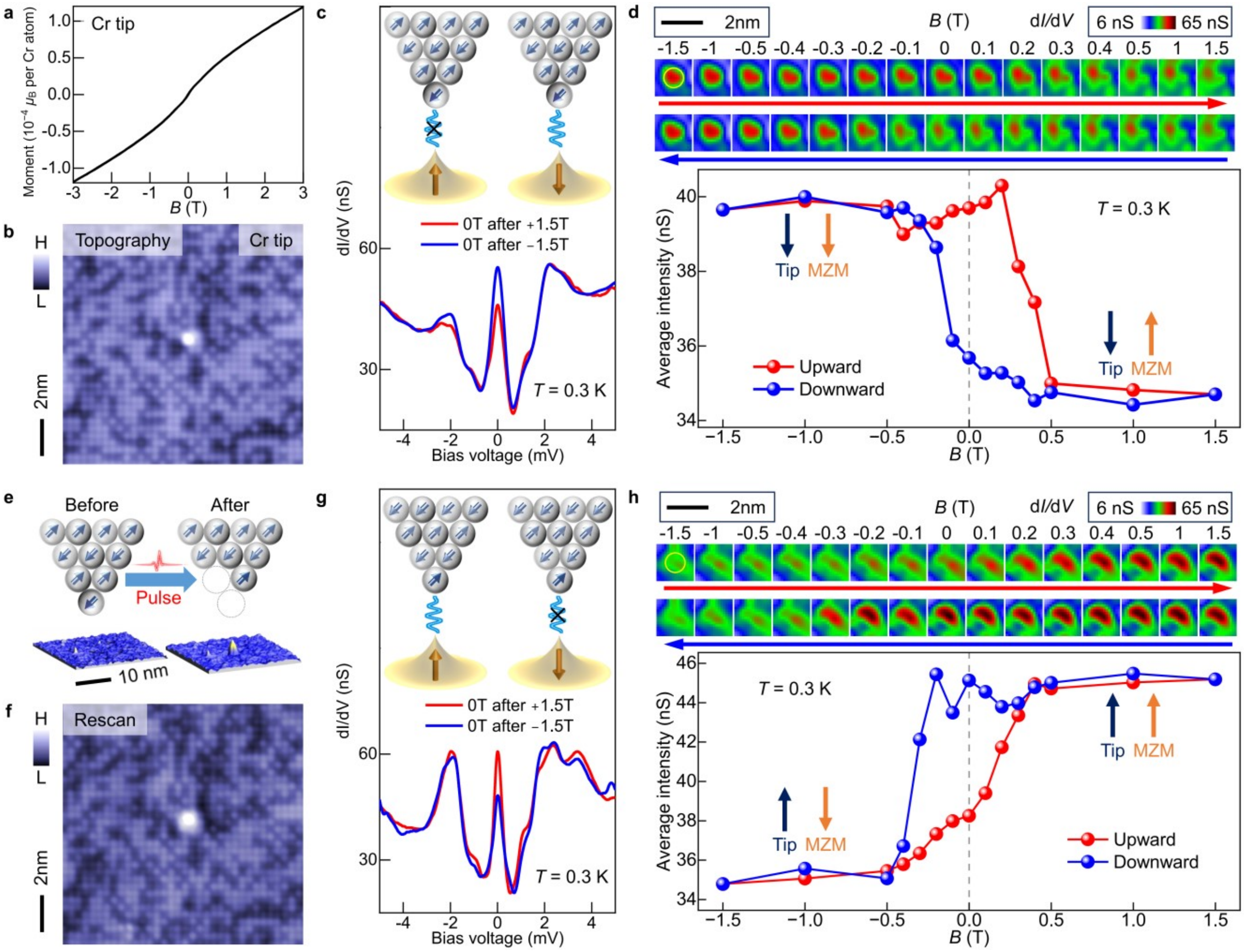

**Figure 4 Hysteretic spin polarization of the MZM measured using Cr tip.** **a,** Magnetization curve of the bulk Cr tip, showing a small net magnetization consistent with its antiferromagnetic nature. **b,** Topography of an interstitial Fe impurity in Fe(Te,Se) imaged using a Cr tip ($V$ = -100mV, $I$ = 0.1nA). **c,** Tunneling spectra acquired at 0T after applying magnetic fields of ±1.5T, respectively ($V$ = -10mV, $I$ = 0.5nA, $V_m$ = 0.1mV). Inset: corresponding spin configurations. **d,** Upper panels: zero-energy maps acquired at the impurity under a sequence of magnetic fields ($V$ = -10mV, $I$ = 0.5nA, $V_m$ = 0.1mV). Lower panel: ZBS intensity extracted from the center of these maps (averaged over the circle shown in the top-left panel map), yielding a hysteresis loop with exchange bias. **e,** Modification of the tip spin direction by applying a voltage pulse after retracting the tip far away from the impurity. The pulse deposits several atoms onto the sample surface (lower two topographies; $V$ = -100mV and $I$ = 0.1nA) which can alter the tip-apex spin orientation. **f,** Topographic image of the same interstitial Fe impurity acquired using the modified Cr tip ($V$ = -100mV, $I$ = 0.1nA). **g,** Tunneling spectra acquired at the same impurity at 0T after applying magnetic fields of ±1.5T, respectively ($V$ = -10mV, $I$ = 0.5nA, $V_m$ = 0.1mV). The spectra exhibit opposite polarity compared with panel **c**, consistent with a change in the tip spin direction. Inset: corresponding spin configurations. **h,** Upper panels: zero-energy maps acquired at the impurity under a sequence of magnetic fields ($V$ = -10mV, $I$ = 0.5nA, $V_m$ = 0.1mV). Lower panel: ZBS intensity extracted from the center of these maps, yielding a hysteresis loop with exchange bias.

# References:

1 Kitaev, A. Y. Unpaired Majorana fermions in quantum wires. *Physics-Uspekhi* **44**, 131 (2001).

2 Nayak, C. et al. Non-Abelian anyons and topological quantum computation. *Rev. Mod. Phys.* **80**, 1083-1159 (2008).

3 Elliott, S. R. et al. Colloquium: Majorana fermions in nuclear, particle, and solid-state physics. *Rev. Mod. Phys.* **87**, 137-163 (2015).

4 Sun, H.-H. et al. Detection of Majorana zero mode in the vortex. *npj Quantum Mater.* **2**, 34 (2017).

5 Lutchyn, R. M. et al. Majorana zero modes in superconductor–semiconductor heterostructures. *Nat. Rev. Mater.* **3**, 52-68 (2018).

6 Fernandes, R. M. et al. Iron pnictides and chalcogenides: a new paradigm for superconductivity. *Nature* **601**, 35-44 (2022).

7 Yazdani, A. et al. Hunting for Majoranas. *Science* **380**, eade0850 (2023).

8 Rachel, S. et al. Majorana quasiparticles in atomic spin chains on superconductors. *Phys. Rep.* **1099**, 1-28 (2025).

9 Yin, J. X. et al. Observation of a robust zero-energy bound state in iron-based superconductor Fe(Te,Se). *Nat. Phys.* **11**, 543-546 (2015).

10 Yu, L. U. H. Bound state in superconductors with paramagnetic impurities. *Acta Phys. Sin.* **21**, 75 (1965).

11 Shiba, H. Classical Spins in Superconductors. *Prog. Theor. Phys.* **40**, 435-451 (1968).

12 Rusinov, A. Theory of gapless superconductivity in alloys containing paramagnetic impurities. *Sov. Phys. JETP* **29**, 1101-1106 (1969).

13 Yazdani, A. et al. Probing the Local Effects of Magnetic Impurities on Superconductivity. *Science* **275**, 1767-1770 (1997).

14 Wang, Z. et al. Topological nature of the $FeSe_{0.5}Te_{0.5}$ superconductor. *Phys. Rev. B* **92**, 115119 (2015).

15 Zhang, P. et al. Observation of topological superconductivity on the surface of an iron-based superconductor. *Science* **360**, 182-186 (2018).

16 Fu, L. et al. Superconducting Proximity Effect and Majorana Fermions at the Surface of a Topological Insulator. *Phys. Rev. Lett.* **100**, 096407 (2008).

17 Xu, G. et al. Topological Superconductivity on the Surface of Fe-Based Superconductors. *Phys. Rev. Lett.* **117**, 047001 (2016).

18 Wang, D. et al. Evidence for Majorana bound states in an iron-based superconductor. *Science* **362**, 333-335 (2018).

19 Liu, Q. et al. Robust and Clean Majorana Zero Mode in the Vortex Core of High-Temperature Superconductor $Li_{0.84}Fe_{0.16}OHFeSe$. *Phys. Rev. X* **8**, 041056 (2018).

20 Machida, T. et al. Zero-energy vortex bound state in the superconducting topological surface state of Fe(Se,Te). *Nat. Mater.* **18**, 811-815 (2019).

21 Li, M. et al. Ordered and tunable Majorana-zero-mode lattice in naturally strained LiFeAs. *Nature* **606**, 890–895 (2022).

22 Jiang, K. et al. Quantum Anomalous Vortex and Majorana Zero Mode in Iron-Based Superconductor Fe(Te,Se). *Phys. Rev. X* **9**, 011033 (2019).

23 Lin, Y. S. et al. Direct Observation of Quantum Anomalous Vortex in Fe(Se,Te). *Phys. Rev. X*

**13**, 011046 (2023).

24 Chen, L. et al. Spontaneous Nernst effect in the iron-based superconductor $Fe_{1+y}Te_{1-x}Se_x$. *Phys. Rev. B* **102**, 054503 (2020).

25 Liu, C. et al. Zero-energy bound states in the high-temperature superconductors at the two-dimensional limit. *Sci. Adv.* **6**, eaax7547 (2020).

26 Wang, Z. et al. Evidence for dispersing 1D Majorana channels in an iron-based superconductor. *Science* **367**, 104-108 (2020).

27 Fan, P. et al. Observation of magnetic adatom-induced Majorana vortex and its hybridization with field-induced Majorana vortex in an iron-based superconductor. *Nat. Commun.* **12**, 1348 (2021).

28 Zhang, S. S. et al. Field-free platform for Majorana-like zero mode in superconductors with a topological surface state. *Phys. Rev. B* **101**, 100507 (2020).

29 Sticlet, D. et al. Spin and Majorana Polarization in Topological Superconducting Wires. *Phys. Rev. Lett.* **108**, 096802 (2012).

30 He, J. J. et al. Selective Equal-Spin Andreev Reflections Induced by Majorana Fermions. *Phys. Rev. Lett.* **112**, 037001 (2014).

31 Takuto Kawakami and Xiao Hu. Evolution of Density of States and a Spin-Resolved Checkerboard-Type Pattern Associated with the Majorana Bound State. *Phys. Rev. Lett.* **115**, 177001 (2015).

32 Sun, H.-H. et al. Majorana Zero Mode Detected with Spin Selective Andreev Reflection in the Vortex of a Topological Superconductor. *Phys. Rev. Lett.* **116**, 257003 (2016).

33 Lun-Hui Hu et al. Theory of spin-selective Andreev reflection in the vortex core of a topological superconductor. *Phys. Rev. B* **94**, 224501 (2016).

34 Jeon, S. et al. Distinguishing a Majorana zero mode using spin-resolved measurements. *Science* **358**, 772-776 (2017).

35 Jäck, B. et al. Observation of a Majorana zero mode in a topologically protected edge channel. *Science* **364**, 1255-1259 (2019).

36 Wang, D. et al. Spin-Polarized Yu-Shiba-Rusinov States in an Iron-Based Superconductor. *Phys. Rev. Lett.* **126**, 076802 (2021).

37 Jäck, B. et al. Detecting and distinguishing Majorana zero modes with the scanning tunnelling microscope. *Nat. Rev. Phys.* **3**, 541-554 (2021).

38 Meier, F. et al. Revealing Magnetic Interactions from Single-Atom Magnetization Curves. *Science* **320**, 82-86 (2008).

39 Uldemolins, M. et al. Hund's coupling mediated multi-channel quantum phase transition of a single magnetic impurity in Fe(Se, Te). *Nat. Commun.* **15**, 8526 (2024).

40 Thampy, V. et al. Friedel-Like Oscillations from Interstitial Iron in Superconducting $Fe_{1+y}Te_{0.62}Se_{0.38}$. *Phys. Rev. Lett.* **108**, 107002 (2012).

41 Chatzopoulos, D. et al. Spatially dispersing Yu-Shiba-Rusinov states in the unconventional superconductor $FeTe_{0.55}Se_{0.45}$. *Nat. Commun.* **12**, 298 (2021).

42 Tae Hee Kim, Jagadeesh S. Moodera. Large spin polarization in epitaxial and polycrystalline Ni films. *Phys. Rev. B* **69**, 020403(R) (2004).

43 Gustav Mörée and Mats Leijon. Review of Hysteresis Models for Magnetic Materials. *Energies* **16**, 3908 (2023).

44 Nogués, J. et al. Exchange bias. *J. Magn. Magn. Mater.* **192**, 203-232 (1999).

45 Donati, F. et al. Magnetic remanence in single atoms. *Science* **352**, 318-321 (2016).

46 Andreas Kreisel, Peter J. Hirschfeld, Brian M. Andersen. On the remarkable superconductivity of FeSe and its close cousins. *Symmetry* **12**, 1402 (2020).

47 Yin, J.X., Pan, S.H. & Zahid Hasan, M. Probing topological quantum matter with scanning tunnelling microscopy. *Nat. Rev. Phys.* **3**, 249–263 (2021).

48 Dai, P. Antiferromagnetic order and spin dynamics in iron-based superconductors. *Rev. Mod. Phys.* **87**, 855-896 (2015).

49 Zaki, Nader et al. Time-reversal symmetry breaking in the Fe-chalcogenide superconductors, *Proc. Natl. Acad. Sci. U.S.A.* **118**, e2007241118 (2021).

50 Li, Y. et al. Electronic properties of the bulk and surface states in $Fe_{1+y}Te_{1-x}Se_x$. *Nat. Mater.* **20**, 1221-1227 (2021).

51 Farhang, C. et al. Revealing the Origin of Time-Reversal Symmetry Breaking in Fe-Chalcogenide Superconductor $FeTe_{1-x}Se_x$. *Phys. Rev. Lett.* **130**, 046702 (2023).

52 Qiu, G. et al. Emergent ferromagnetism with superconductivity in Fe(Te,Se) van der Waals Josephson junctions. *Nat. Commun.* **14**, 6691 (2023).

53 Roppongi, M. *et al.* Topology meets time-reversal symmetry breaking in $FeSe_{1-x}Te_x$ superconductors. *Nat. Commun.* **16**, 6573 (2025).

# Methods

## Single crystal growth

Single crystals of $FeTe_{0.55}Se_{0.45}$ are grown by a horizontal unidirectional solidification method. Stoichiometric amount of Fe, Te and Se powders are mixed together and sealed in a silica ampoule under vacuum. The sealed silica tube was sealed inside a second evacuated quartz tube to avoid accidental crack. The assembly was slowly heated to 660 °C and held for 12 h, then heated to 900 ° C and maintained for 12 h, and subsequently to 1050 °C at a rate of 3 °C/ min and soaked there for 12 h for fully melting. After that, it was cooled down to 930 °C within 0.5 h, then slowly down to 300 °C at 2°C/h, followed by furnace cooling.

## Fabrication of Ni tips

The ferromagnetic Ni tips were fabricated via constant-current electrochemical etching. Prior to etching, the nickel wire surface was rubbed with sandpaper to remove the oxide layer, followed by ultrasonic cleaning in deionized water to eliminate residual debris. A Pt/Ir alloy wire served as the cathode and was immersed in 4.8 wt% KCl solution. A nickel wire (diameter 0.5 mm, purity 99.99%) was used as the anode, with approximately 3 mm of its length submerged in the electrolyte. In KCl solution, the oxidation of Ni is thermodynamically preferred over that of water[54]. A constant current of 0.5 A and 8-9 V voltage were applied using a DC power supply. The selected current promotes intense etching and electrolyte convection, which prevents the accumulation of $NiCl_2$ near the nickel wire. After approximately 200 seconds, the current drops abruptly as the wire breaks at the etching point, yielding a sharp tip. It is imperative to precisely control the etching duration, as excessive or insufficient etching times can adversely affect the tip apex geometry, which in turn has a detrimental impact on subsequent spin-polarized scanning tunneling microscopy (STM) experiments. Following etching, the Ni tip was rinsed sequentially in distilled water and alcohol to remove residual salts like $NiCl_2$ and organic contaminants. The fabricated Ni tips typically exhibit a smooth surface and a sharp tip apex, making them suitable for both atomic-resolution STM and spin-polarized STM measurements. After preparation, the Ni tips were immediately transferred into ultrahigh-vacuum STM chamber. Prior to use, the Ni tips were annealed in situ to remove surface oxides, ensuring a clean nickel-terminated apex.

## Fabrication of Cr tips

The antiferromagnetic Cr tips were fabricated via constant-current electrochemical etching, following a procedure analogous to that used for nickel tips. The chromium rods were first machined from a high-purity (99.99%) polycrystalline Cr ingot. Due to the brittle nature of Cr, the rod surface was carefully rubbed with sandpaper to remove the native oxide layer and then ultrasonically cleaned in deionized water to eliminate any residual debris. For the electrochemical etching, a Pt/Ir alloy wire served as the cathode and was immersed in an 8.5 wt% NaOH aqueous solution[55,56]. A chromium rod (diameter 0.5 mm) was used as the anode, with approximately 3 mm of its length submerged in the electrolyte. A constant current of 0.5 A and 8-9 V voltage was applied using a DC power supply. The etching process lasted about 200 seconds, the current dropped abruptly as the rod breaks at the etching point, thereby producing a sharp tip. Following etching, the Cr tip was sequentially rinsed in distilled water and ethanol to remove residual salts like $Na_2CrO_4$ and organic contaminants. The resulting Cr tips typically exhibit a smooth surface and a sharp tip apex, rendering them suitable for both atomic-resolution and spin-polarized STM. After preparation, the Cr tips were immediately transferred into ultrahigh-vacuum STM chamber. Prior to use, the Cr tips were annealed in situ to remove surface oxides, ensuring a clean chromium-terminated apex.

## STM measurements

Fe(Te,Se) samples were mounted on a beryllium copper plate and cleaved *in situ* by tapping a glued rod at 77K. After cleavage, the samples were promptly transferred to the STM head. STM measurements were carried out in ultrahigh vacuum at a base temperature of 280mK (unless otherwise specified) using a single-shot $^3He$ cryostat, with each run lasting over 90 hours. A magnetic field, applied perpendicular to the sample surface was generated by a superconducting Nb/Ti solenoid. Topographic images were acquired with bias voltage $V$= -100mV and current $I$ = 100pA. Differential conductance ($dI/dV$) spectra and maps were acquired using a standard lock-in technique at 977.131 Hz with a modulation amplitude of 0.1 mV. The tunneling junction was set at $V$ = -10mV and $I$ = 200pA. To estimate the electronic temperature, we measured a polycrystalline Pb sample using a polycrystalline Pt/Ir tip. We then fit the superconducting gap using standard BCS theory, yielding an electronic temperature of 310mK in Extended Data Fig. 1. Extended Data Fig. 2 shows a large-field-of-view topographic image of $FeTe_{0.55}Se_{0.45}$, revealing a few scattered interstitial Fe impurities. The concentration of these impurities is estimated to be ~0.01%.

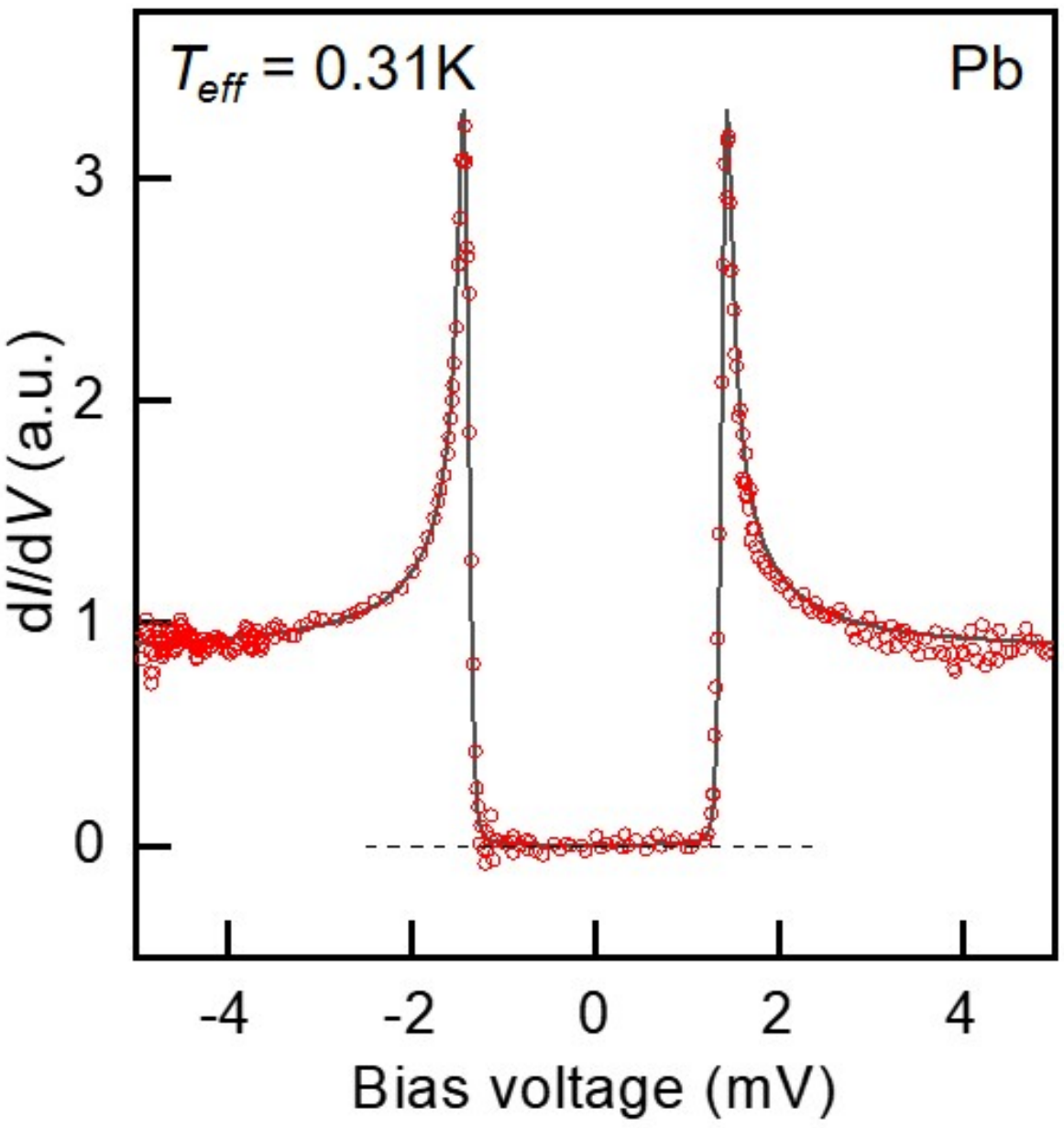

**Extended Data Fig. 1 Estimating the electronic temperature.** We fit the superconducting gap of Pb (open circles) with the standard BCS formula (solid line).

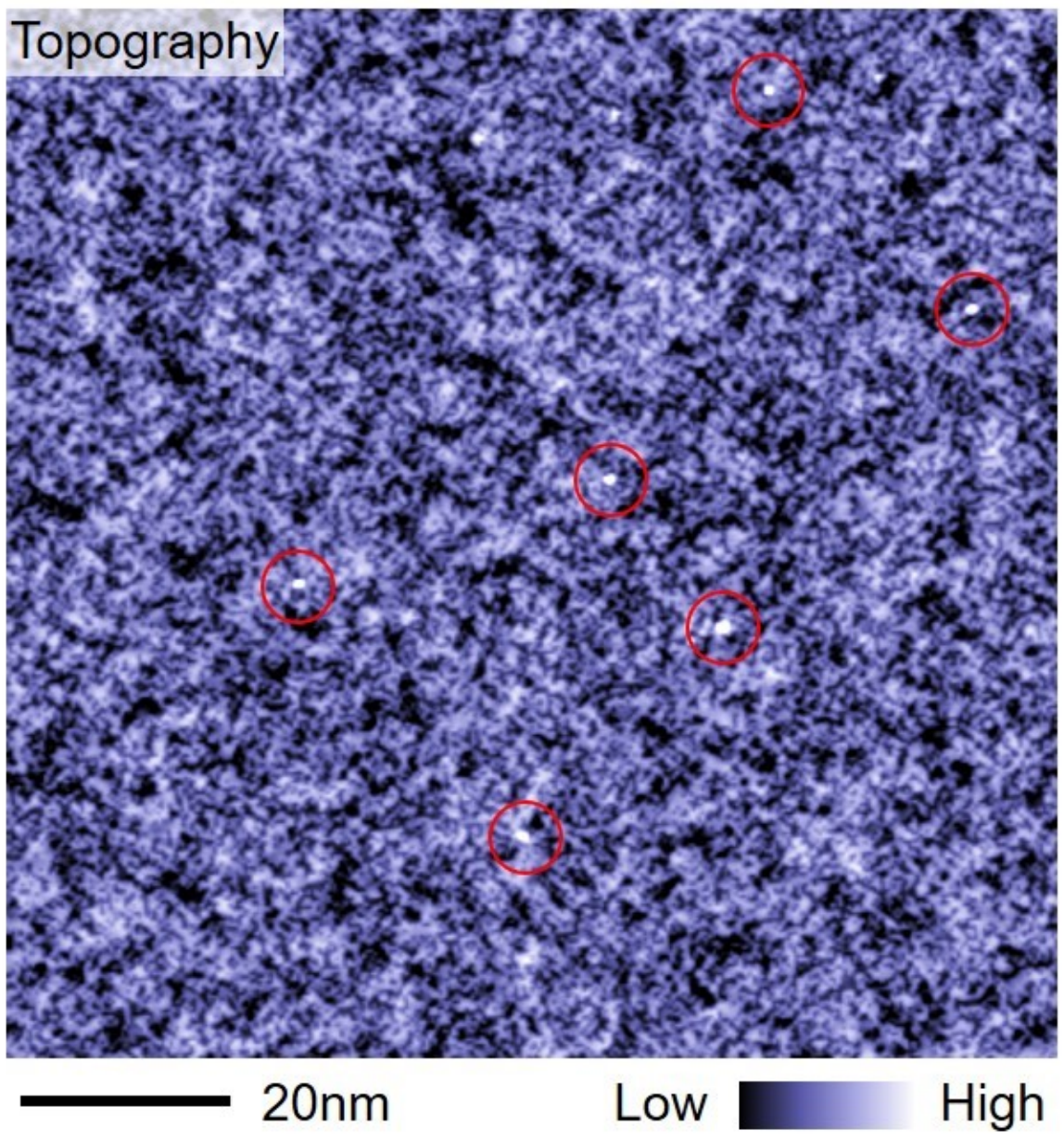

**Extended Data Fig. 2 Large-field-of-view topographic image of $FeTe_{0.55}Se_{0.45}$.** The red circles mark dilute interstitial Fe impurities.

## Comparison of tunneling spectra by nonmagnetic and magnetic tips

In Extended Data Fig. 3, we compare the tunneling spectra taken in clean regions of $FeTe_{0.55}Se_{0.45}$ with Pt/Ir (nonmagnetic), Cr and Ni tips. All three datasets show full gap behavior with identical peak-to-peak energy distances. The limited spectral differences in spectral shape can be attributed to the fact that the $FeTe_{0.55}Se_{0.45}$ has some electronic inhomogeneity, thus measurements with different tips probing different sample locations can naturally appear slightly different. Overall, we do not detect strong pair-breaking effects associated with the magnetism of the tips.

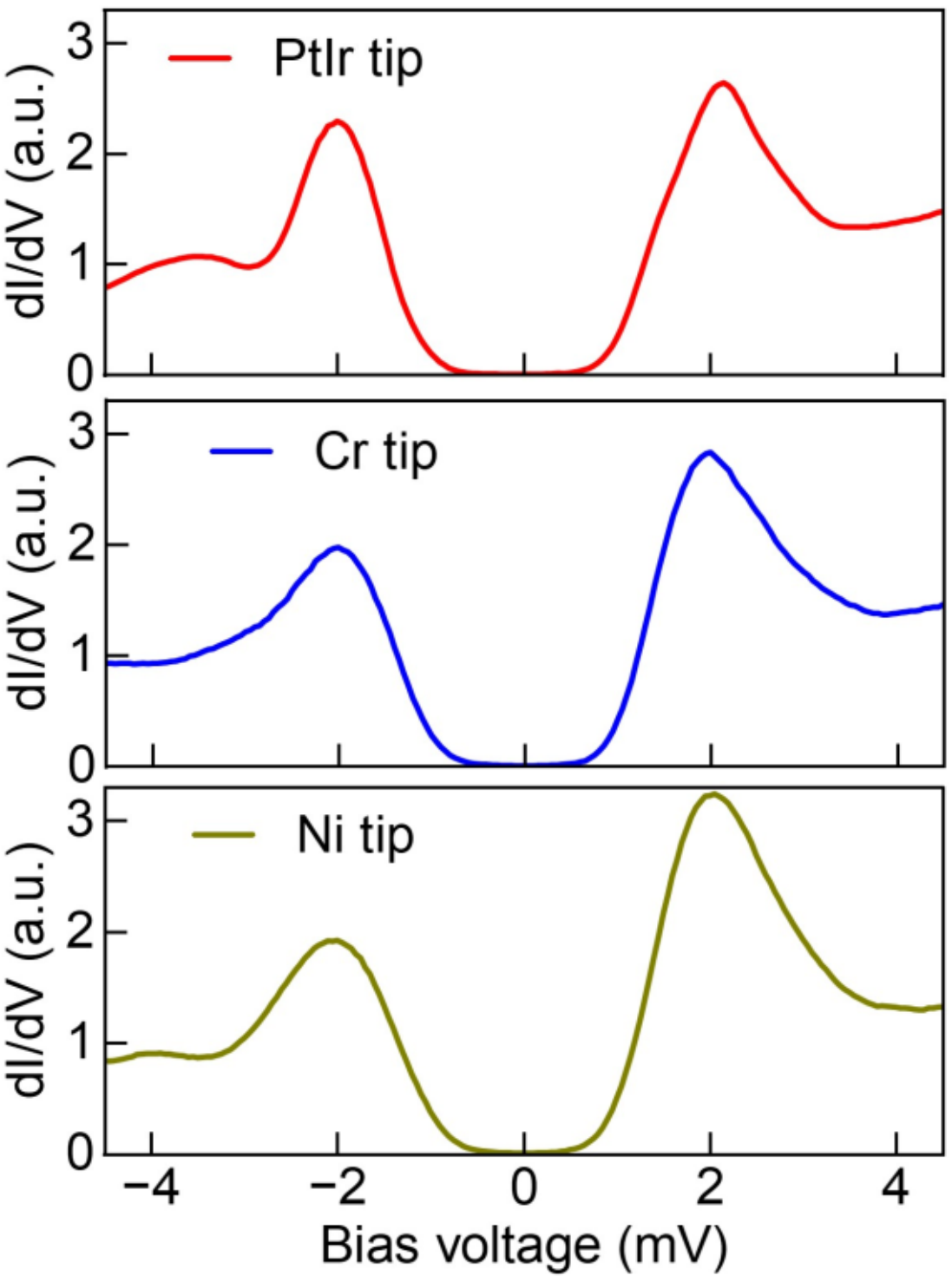

**Extended Data Fig. 3 Tunneling spectra taken with different tips on clean region of $FeTe_{0.55}Se_{0.45}$.** All data were taken with $V = -10$ mV, $I = 0.2$ nA, $V_m = 0.1$ mV.

## Further calibration of tip magnetization

We use scanning tunneling microscopy on $Fe_{1+x}Te$ to provide an independent calibration of the tip magnetization. With a nonmagnetic Pt/Ir tip, we observe a square lattice with C4 symmetry, as shown in Extended Data Fig. 4**a**. By contrast, with a Cr tip, we observe 1×2 enlarged supercells, consistent with the stripe antiferromagnetic order in $Fe_{1+x}Te$ (Extended Data Fig. 4**b**), serving as evidence for the spin polarization of the Cr tip[57]. We further acquire the topographic data under a magnetic field of +1.5T and -1.5T, respectively, and do not detect a phase change of the stripe (Extended Data Figs. 4**c** and **d**), confirming that the Cr tip magnetization direction is unchanged within ±1.5T. With a Ni tip, we also observe 1×2 enlarged supercells, consistent with the stripe antiferromagnetic order in $Fe_{1+x}Te$ (Extended Data Fig. 4**e**), serving as evidence for the spin-polarization of the Ni tip. We further acquire the topographic data under a magnetic field of +10mT and -10mT, respectively, and detect a π phase change of the stripe (Extended Data Figs. 4**f-h**), confirming that the Ni tip magnetization is switched by a magnetic field of 10mT. These magnetization calibrations are highly consistent with our loop measurement in the main text.

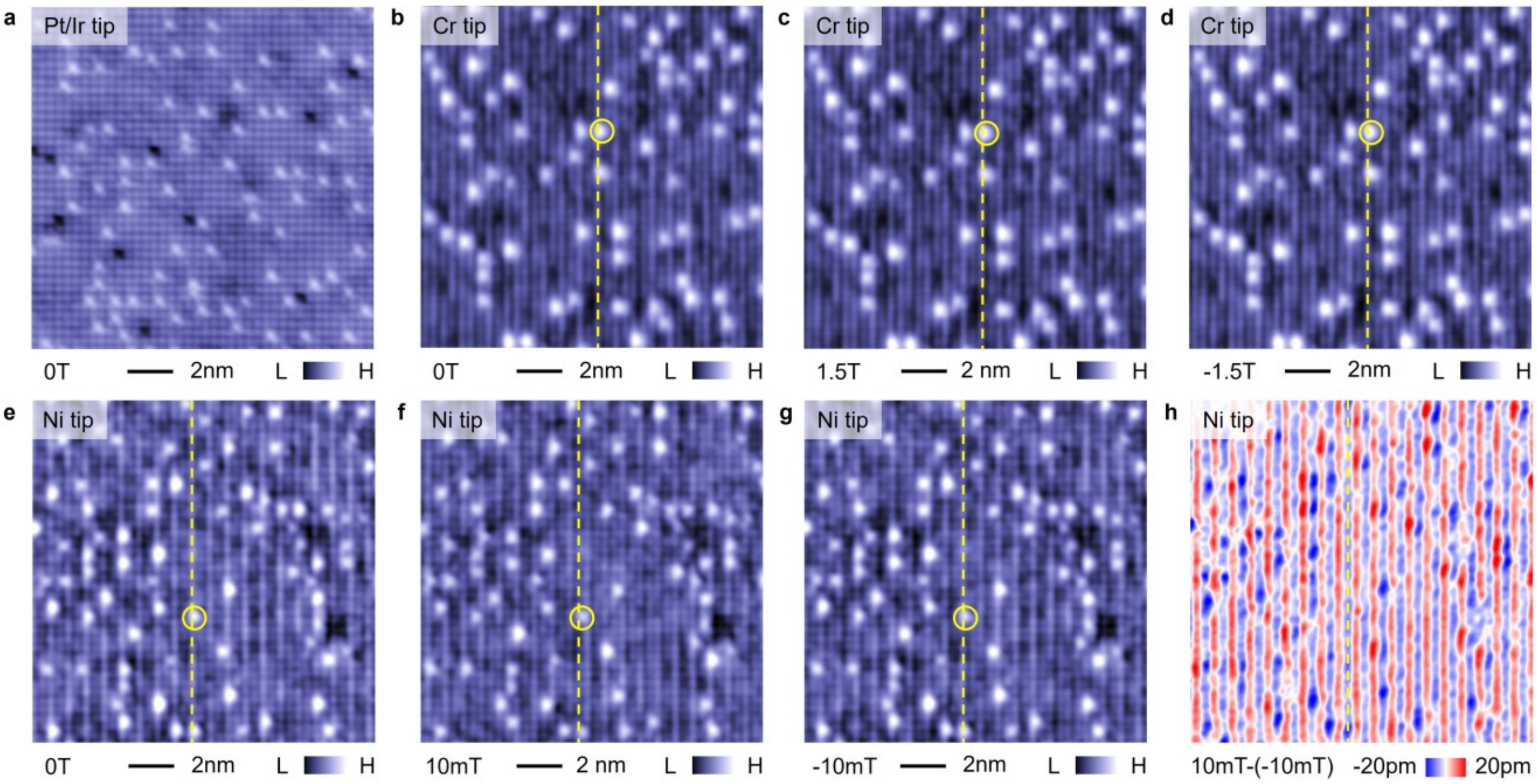

**Extended Data Fig. 4 Further calibration of tip magnetization using $Fe_{1+x}Te$. a**, Topographic image of $Fe_{1+x}Te$ obtained using a Pt/Ir tip. **b, c, d**, Topographic images of $Fe_{1+x}Te$ obtained using a Cr tip at 0 T, +1.5 T and −1.5 T, respectively. The yellow line and circle are guides that mark the same atomic position. **e, f, g**, Topographic images of $Fe_{1+x}Te$ obtained using a Ni tip at 0 T, +10 mT and −10 mT, respectively. The yellow line and circle are guides that mark the same atomic position. **h**, Subtraction of the topographic data taken at +10 mT and −10 mT. All data were acquired at $V = -50$ mV, $I = 0.5$ nA.

## Discussion on the necessity of hysteresis-loop measurements

In an early spin-polarized measurement[36] using a hard ferromagnetic tip, the zero-energy peak induced by a deposited Fe adatom in Fe(Te,Se) exhibits no spin contrast when measured at ±20mT after polarization with 1.5T. This result has been interpreted as challenging the existence of MZM in iron-based superconductors[7,8,37]. First, the zero-energy peak induced by an Fe adatom deposited on Fe(Te,Se) at 4K may differ from the robust ZBS associated with interstitial Fe impurity formed during high-temperature growth. Second, if the relevant state has a spin-switching field larger than 20mT, then an applied field of ±20mT would be insufficient to reverse either the tip magnetization or the state’s spin polarization, and such a measurement would therefore fail to detect spin contrast. This consideration highlights that measuring a complete hysteresis loop is necessary to reliably resolve the spin polarization of a quantum state.

## Spin polarized data on a YSR state

Here we present an example of a spin-polarized measurement of a YSR state using an antiferromagnetic Cr tip in Extended Data Fig. 5. The topographic image shows that the impurity pattern is not $C_4$-symmetric; thus, the impurity may be slightly displaced from the ideal $C_4$-symmetric interstitial site. This is a different impurity from those studied in the main paper, but it is from the same sample as a control measurement for a trivial YSR state. We measure the low energy tunneling spectrum at 0T after polarizing the system with ±1T, respectively (because the tip spin orientation is fixed, the external field primarily changes the impurity spin direction). Both tunneling spectra reveal a pair of in-gap states located at ±0.4meV. However, the -0.4meV state is stronger after polarization at +1T, whereas the +0.4meV peak is stronger after polarization at -1T. This observation indicates that the two in-gap states have opposite spin polarization, consistent with the expected spin structure of a YSR state[10-12,34-37]. The spin polarization ratio for the YSR states is calculated to be 12% for both states at ±0.4meV, comparable with that of the MZM ≈11% (extracted from Fig. 4) measured with the same Cr tip.

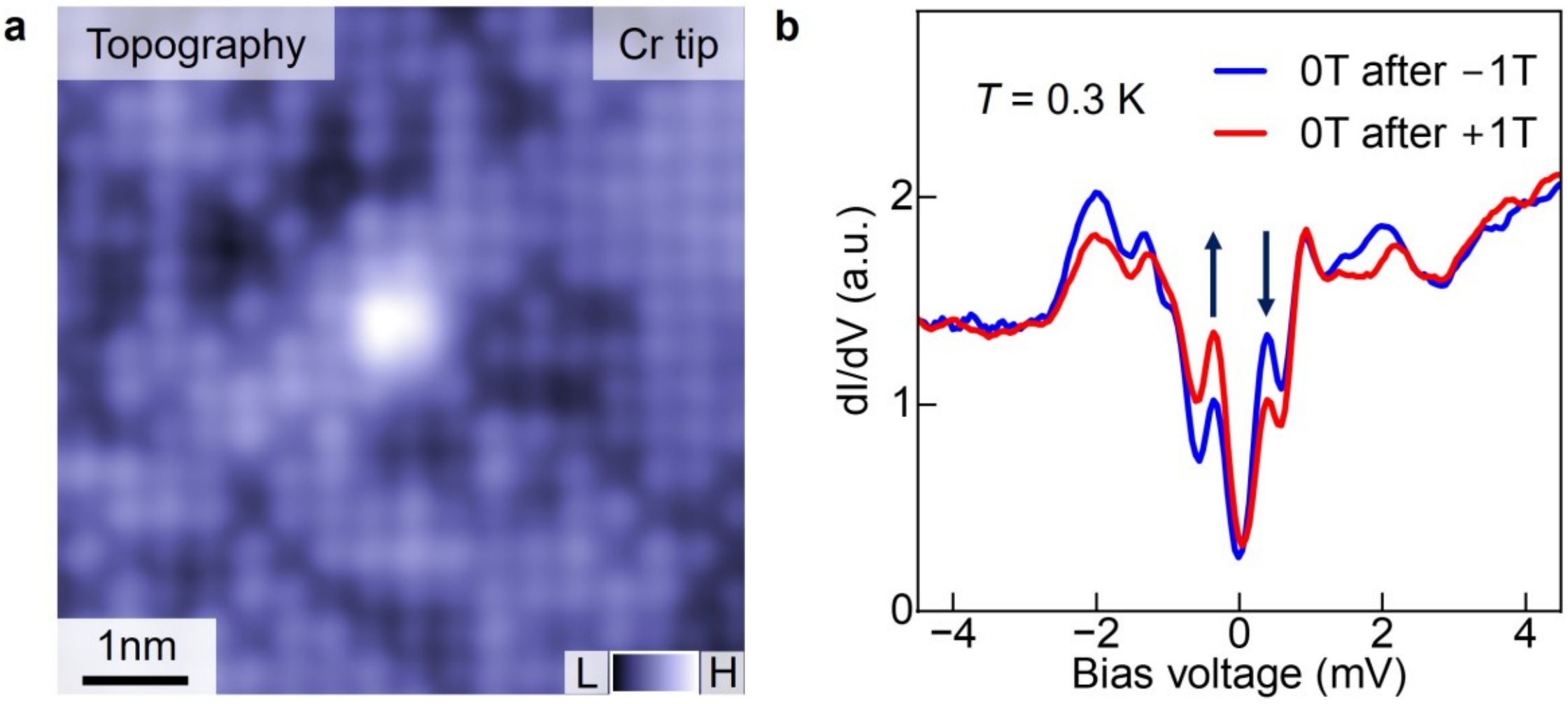

**Extended Data Fig. 5 Spin-polarized data on YSR states. a**, Topographic image of an interstitial Fe impurity that is slightly displaced from the center toward the upper-left direction. **b**, Tunneling spectra acquired at the impurity at 0 T after polarizing the impurity spin with +1 T and −1 T, respectively. The arrows indicate the opposite spin-polarization directions of the pair of YSR states at ±0.4 meV.

## Energy-dependence of the spin-polarization signal

We further analyze the energy dependence of the spin-polarization signal. We subtract the two $\mathrm{d}I/\mathrm{d}V$ spectra in Fig. 2**g** taken with opposite magnetic fields to obtain the spin contrast signal in the lower panel of Extended Data Fig. 6, showing that the spin contrast is strongest at zero-energy. We have checked that analyses of the data in Fig. 2**i** and Fig. 4 also reveal the strongest spin contrast signal at zero-energy. Moreover, the spin contrast data show similarity with those extracted from the spin-polarized STM study at the vortex core in a $Bi_2Te_3/NbSe_2$ heterostructure[32], shown in the upper panel in Extended Data Fig. 6. In both experimental cases, the strong zero-energy spin polarization is accompanied by two weak dips with opposite polarizations. These additional features may result from the weak spin-polarization of the CdGM states, or an unusual spectral weight redistribution effect in the spin-selective tunneling process driven by the spin-polarization of MZM. Nevertheless, the dominant spin-polarization signals at zero-energy are consistent with the MZM scenario.

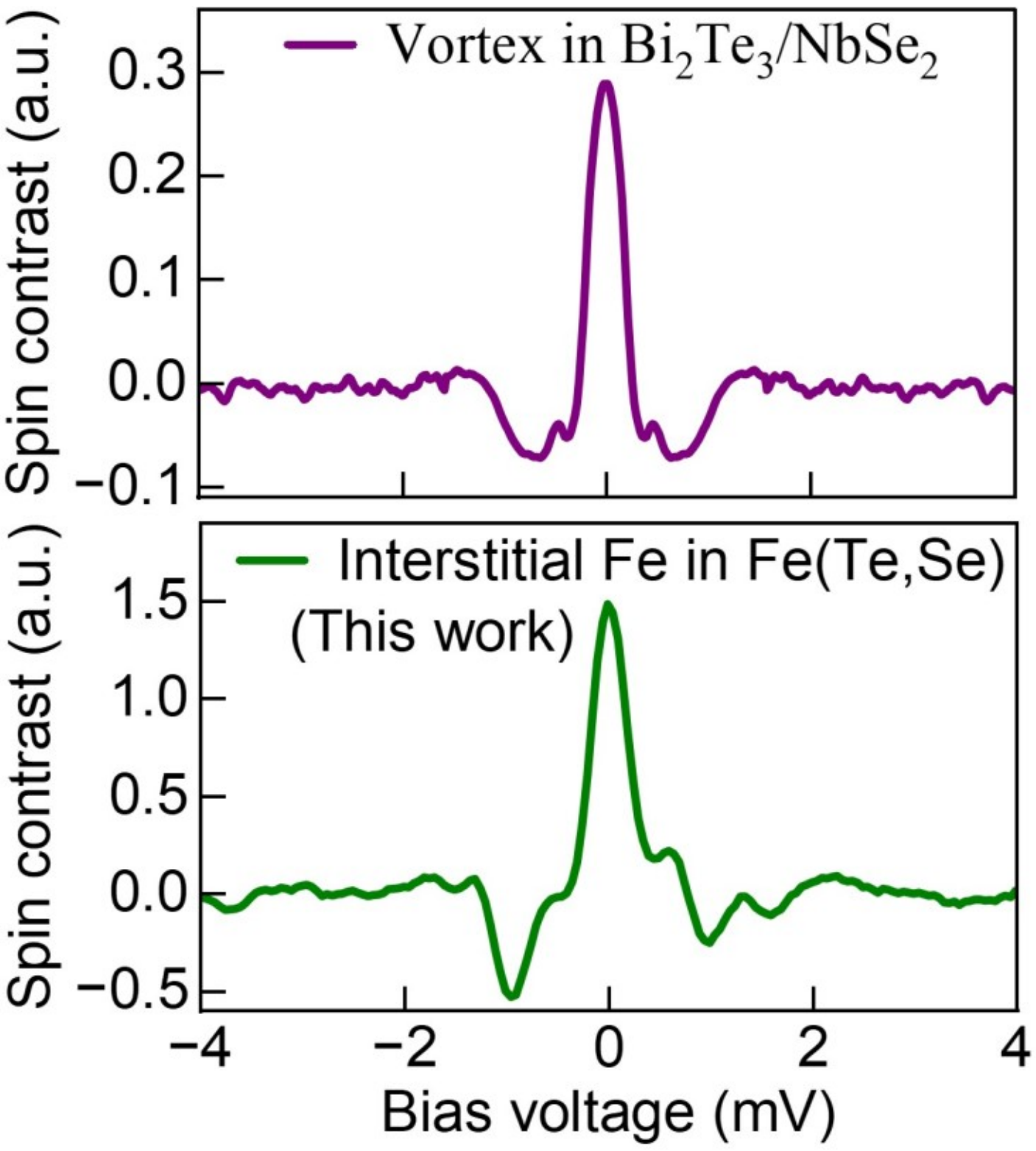

**Extended Data Fig. 6 The spin contrast signal at the field-induced vortex in a $Bi_2Te_3/NbSe_2$ heterostructure[32] (upper panel) and an interstitial Fe impurity in $FeTe_{0.55}Se_{0.45}$ (lower panel).** In both cases, we subtract the $dI/dV$ spectra taken with opposite magnetic fields.

## Limitations of spin-polarization measurement of MZM in field-induced vortex

As shown in the main text, spin-polarization characterization of MZM requires reversing the magnetic field to build up spin contrast between the tip and sample. However, as demonstrated in Extended Data Fig. 7, the field-induced vortices generically change positions between reversed fields. Considering electronic inhomogeneity, such creep of field-induced vortices strongly limits its spin-polarization characterization within our methods.

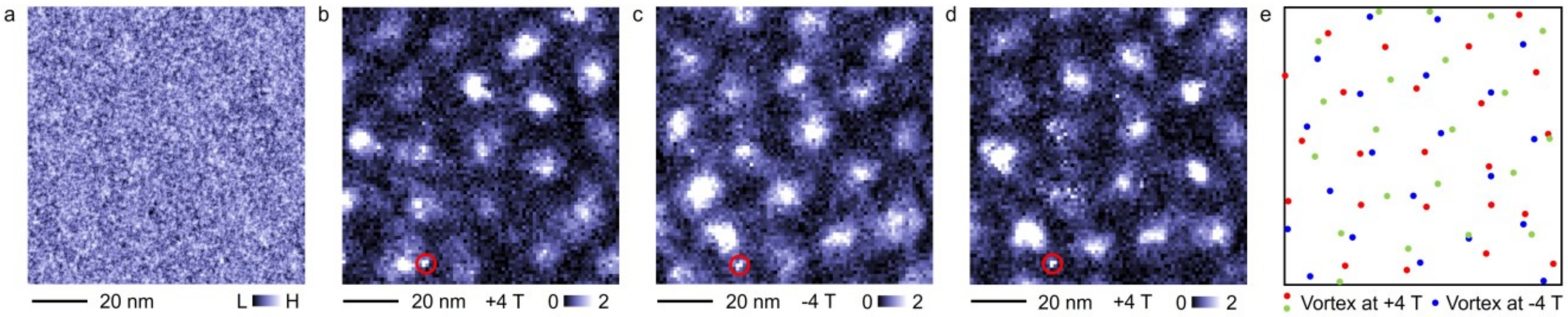

**Extended Data Fig. 7 Creep of field-induced vortices under magnetic-field cycling. a**, Topographic image of $FeTe_{0.55}Se_{0.45}$. **b–d**, Zero-energy $dI/dV$ maps acquired sequentially at $B = +4$ T (**b**), −4 T (**c**), and +4 T (**d**) with a Pt/Ir tip, showing bright vortex cores. **e**, Scatter plot of vortex positions, demonstrating vortex creep during field sequence.

## Characterization of the topological surface state

To examine the topological electronic structure of $FeTe_{0.55}Se_{0.45}$, we performed high-resolution laser-based angle-resolved photoemission spectroscopy (ARPES) measurements on the samples from the same batch as those used in the spin-polarized STM experiments. The measurements were conducted along the high-symmetry Γ–M direction at 15 K using a 7-eV laser and a DA30 electron analyzer, with an overall energy resolution of ≈3meV. As shown in Extended Data Fig. 8, the spectra near Γ resolve two approximately linear branches that cross close to the Fermi level, forming a clear Dirac-cone-like dispersion. The dashed curves serve as guides to the eye. This dispersion agrees with previous ARPES observations[15] of the topological surface state in $FeTe_{0.55}Se_{0.45}$. These measurements therefore provide independent evidence that samples from the same growth batch host the topological surface-state band relevant to interpreting the ZBS.

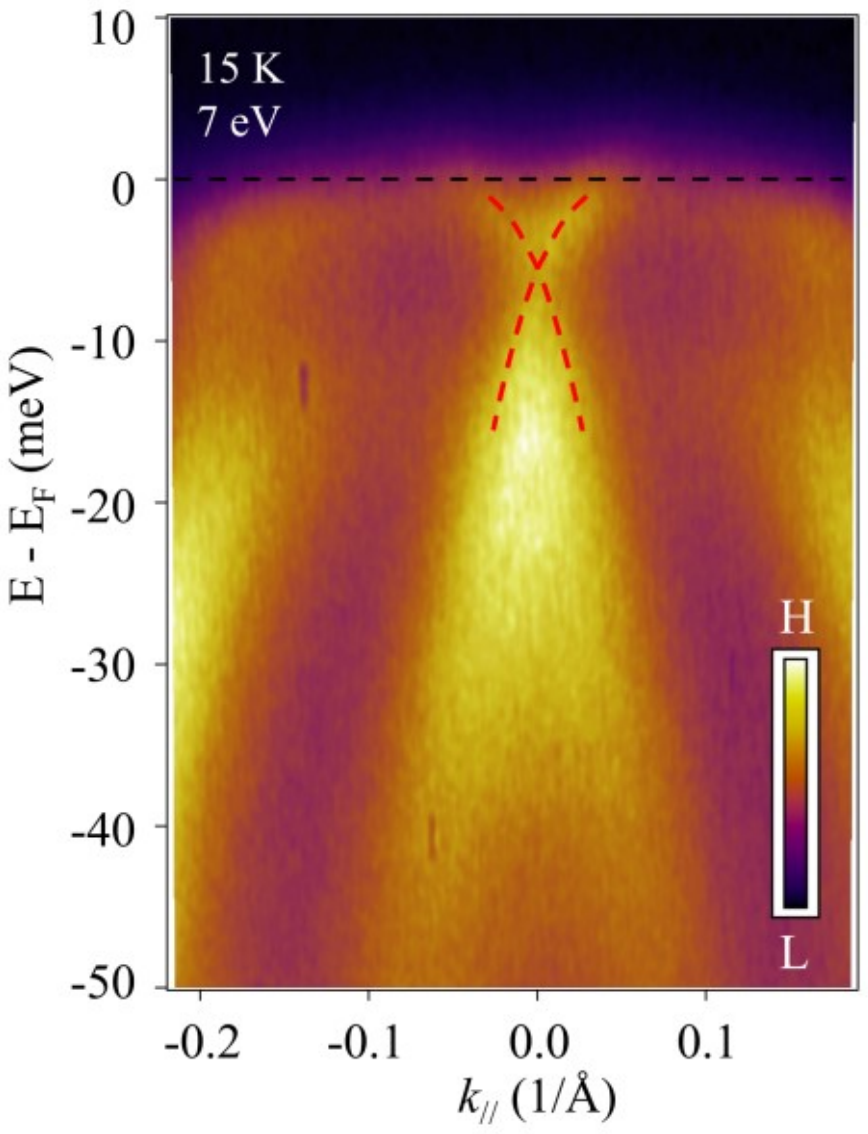

**Extended Data Fig. 8 High-resolution ARPES intensity of $FeTe_{0.55}Se_{0.45}$ near the Γ point measured at 7 eV and 15 K, distinctly resolving the dispersion of Dirac surface state.** The dashed curves serve as guides to the eye highlighting the two branches of the topological surface states, where the Dirac point is located near the Fermi level.

## First-principles calculations on the magnetic anisotropy

Density functional theory calculations are performed using the Vienna ab initio simulation (VASP) package. The projector-augmented wave potential is adopted with the plane-wave energy cutoff set at 405 eV[58], together with a Perdew-Burke-Ernzerhof (GGA-PBE)[59,60] exchange-correlation functional. Magnetization is included for all the calculations. We model the experimental FeTeSe substrate with a two-layer slab, and the interstitial Fe is put on top of the center of an enlarged 3×3 supercell, see Extended Data Fig. 9. During the structural relaxations, the atoms of the bottom layer are fixed as the bulk, while the atoms of the top layer are free to relax. A 5×5×1 k mesh is applied and the convergence criteria for the total energy and force are set to be $10^{-6}$ eV and $10^{-3}$ eV/Å, respectively.

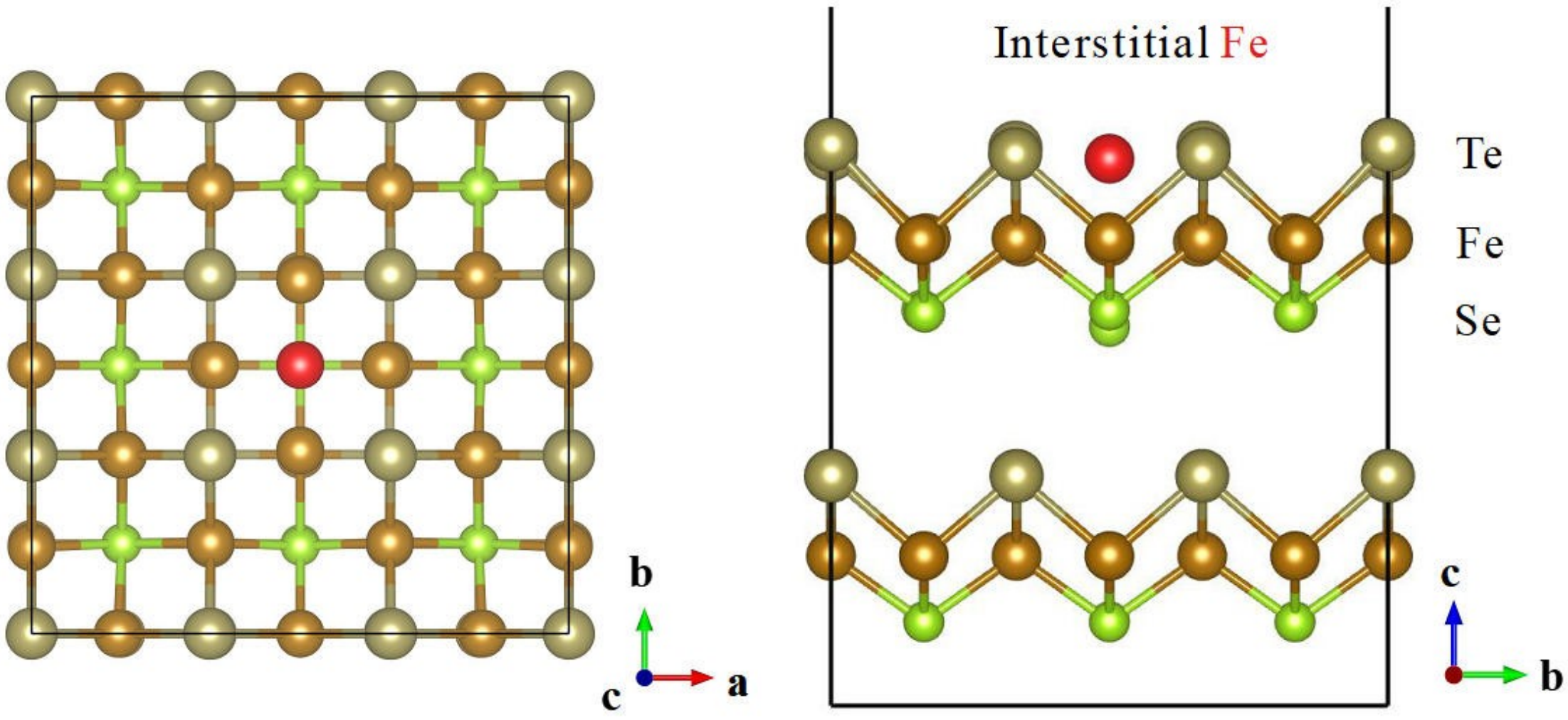

**Extended Data Fig. 9 Slab model of interstitial Fe on top of Fe(Te,Se) surface.** Left panel, top view. Right panel, side view.

From first-principles calculations, we find that binding energy of the interstitial Fe at a Te hollow site is substantially larger than at a Se hollow site. Moreover, the calculated local magnetic moment of interstitial Fe at a Te hollow site is $\approx 2.5\mu_B$, close to the experimental value[40], whereas at a Se hollow site it is only $\approx 0.3\mu_B$. These results indicate that interstitial Fe preferentially occupies Te hollow site in experiment. We therefore adopt this configuration in the subsequent calculations.

To estimate the coercive-field scale associated with the interstitial Fe, we calculate the magnetic anisotropic energy of the slab model. We find that the easy axis lies out of plane, relative to the in-plane direction, the energy gain $\Delta E$ = 0.374meV. The magnetic (Zeeman) energy in an external field is given by $E_{\mathrm{magnetic}} = g\mathbf{M} \cdot \mathbf{B}$, where $g$ is the Landé g-factor (taken as 2), $\mathbf{M}$ is the local magnetic moment, and $\mathbf{B}$ is the applied magnetic field. $\Delta E$ corresponds to an effective magnetic field of ≈1.3 T. This value provides an upper bound on the coercive field and is consistent with our experimental observations.

## Spin dependent conductance associated with MZM

To simulate the quantum anomalous vortex nucleated at an interstitial Fe impurity in Fe(Te,Se) with topologically nontrivial band structure, we perform numerical calculations within a minimal theoretical model. We consider a strong topological insulator with conventional *s*-wave pairing, whose Hamiltonian is

$$
\mathcal{H}_{\mathrm{BdG}}(\boldsymbol{k}) = \begin{pmatrix} \mathcal{H}_{\mathrm{TI}}(\boldsymbol{k}) & \Delta_0\sigma_0(is_2) \\ \Delta_0\sigma_0(-is_2) & -\mathcal{H}^*_{\mathrm{TI}}(-\boldsymbol{k}) \end{pmatrix},
$$

$$
\mathcal{H}_{\mathrm{TI}}(\boldsymbol{k}) = \left[M - m_0\left(\cos k_x + \cos k_y + \cos k_z\right)\right]\sigma_3 s_0 + 2t\left(\sin k_x\, \sigma_1 s_1 + \sin k_y\, \sigma_1 s_2 + \sin k_z\, \sigma_1 s_3\right) - \mu\sigma_0 s_0, \tag{1}
$$

where $\sigma_i$ and $s_j$ are the Pauli matrices acting in orbital and spin space, respectively. The parameters are set to be $\{M, t, \mu, m_0, \Delta_0\} = \{2.5, 0.5, 0, -1, 0.6\}$. The anomalous vortex breaks translational symmetry in the $x$ and $y$ directions. In addition, we impose open boundary conditions along the $z$-direction. To construct the real-space Hamiltonian, we apply the substitutions:

$$
\begin{array}{cl}
\sum_{\boldsymbol{k}} \cos k_i\, \hat{c}^{\dagger}_{\boldsymbol{k}} \hat{c}_{\boldsymbol{k}} & \rightarrow \sum_{\boldsymbol{R}} \frac{\hat{c}^{\dagger}_{\boldsymbol{R}+a_i} \hat{c}_{\boldsymbol{R}} + \hat{c}^{\dagger}_{\boldsymbol{R}} \hat{c}_{\boldsymbol{R}+a_i}}{2} \\
\sum_{\boldsymbol{k}} \sin k_i\, \hat{c}^{\dagger}_{\boldsymbol{k}} \hat{c}_{\boldsymbol{k}} & \rightarrow \sum_{\boldsymbol{R}} \frac{\hat{c}^{\dagger}_{\boldsymbol{R}+a_i} \hat{c}_{\boldsymbol{R}} - \hat{c}^{\dagger}_{\boldsymbol{R}} \hat{c}_{\boldsymbol{R}+a_i}}{2i} \\
\Delta_0 & \rightarrow \Delta_0 e^{i\theta_R} \tanh(R/\xi)
\end{array}
\tag{2}
$$

where $a_{\mathrm{i}}$ is the lattice constant along $i$-direction, $\xi$ is the superconducting coherence length and $\theta_{\mathrm{R}}$ is the polar angle. $\mathrm{e}^{\mathrm{i}\theta_{\mathrm{R}}}$ denotes the superconducting phase winding around the vortex center. In the real-space calculations, we include an additional Zeeman term $M_{\mathrm{z}}\sigma_0 s_{\mathrm{z}}$ ($M_{\mathrm{z}} = 0.5$) at the impurity site in $\mathcal{H}_{\mathrm{TI}}$. By directly diagonalizing the resulting real-space Hamiltonian, we obtain the eigenstates and the local density of states (LDOS), as shown in Extended Data Fig. 10. The local density of states at position $\boldsymbol{r}$ can also be computed using the Green’s function formalism:

$$
\rho(\boldsymbol{r}, \omega) = -\frac{1}{\pi} ImG(\boldsymbol{r}, \boldsymbol{r}, \omega), \tag{3}
$$

This expression can be written in the Lehmann representation,

$$
\mathrm{ImG}(\mathbf{r}, \mathbf{r}, \omega) = \sum_n - \frac{\langle \mathbf{r} | \phi_n \rangle \langle \phi_n | \mathbf{r} \rangle \eta}{\eta^2 + \left( \omega - E_n \right)^2} \tag{4}
$$

where $\phi_{\mathrm{n}}$ is an eigenstate with eigenvalue $E_{\mathrm{n}}$ and $\eta > 0$ is a small broadening parameter.

The MZM wavefunction in the vortex is illustrated in Extended Data Fig. 10**a**. The spin-resolved local density of states indicates that the MZM is fully spin-polarized at the vortex center (Extended Data Fig. 10**b**). This polarization arises from the interplay between intrinsic spin-orbit coupling and the superconducting phase winding, which couples spin to orbital angular momentum. Consequently, only the spin-up component with zero orbital angular momentum remains finite at the vortex center.

In STM measurements, the differential conductance near a vortex core comprises two contributions: normal single-particle tunneling ($\Gamma_{\mathrm{N}}$) and Andreev reflection ($\Gamma_{\mathrm{A}}$), such that $dI/dV \propto \Gamma_{\mathrm{N}} + \Gamma_{\mathrm{A}}$. While the normal contribution is largely spin-independent, tunneling mediated by a Majorana mode is dominated by spin-selective Andreev reflection because the mode is fully spin-polarized. Consider a fully spin-polarized tip. When the tip polarization is parallel to the Majorana spin polarization, spin-selective Andreev reflection is maximized, yielding a prominent conductance peak $G{\uparrow\uparrow}$ as shown in Extended Data Fig. 10**c**. Conversely, when the tip polarization is antiparallel, the resonant Andreev process is suppressed. In this configuration, the conductance $G{\downarrow\uparrow}$ is dominated by the normal-tunneling background ($\Gamma_{\mathrm{N}}$), resulting in a substantially reduced peak height (Extended Data Fig. 10**d**). Ideally, if Andreev reflection greatly exceeds the normal-tunneling background, a fully polarized tip would yield complete spin contrast. However, in realistic measurements, the tip has finite spin polarization. Therefore, the upper bound on the observable spin-contrast signal for a vortex MZM is set by the spin-polarization efficiency of the STM tip. Future work could extend our model to further consider $s\pm$ pairing and possible time-reversal symmetry-breaking at the surface[61].

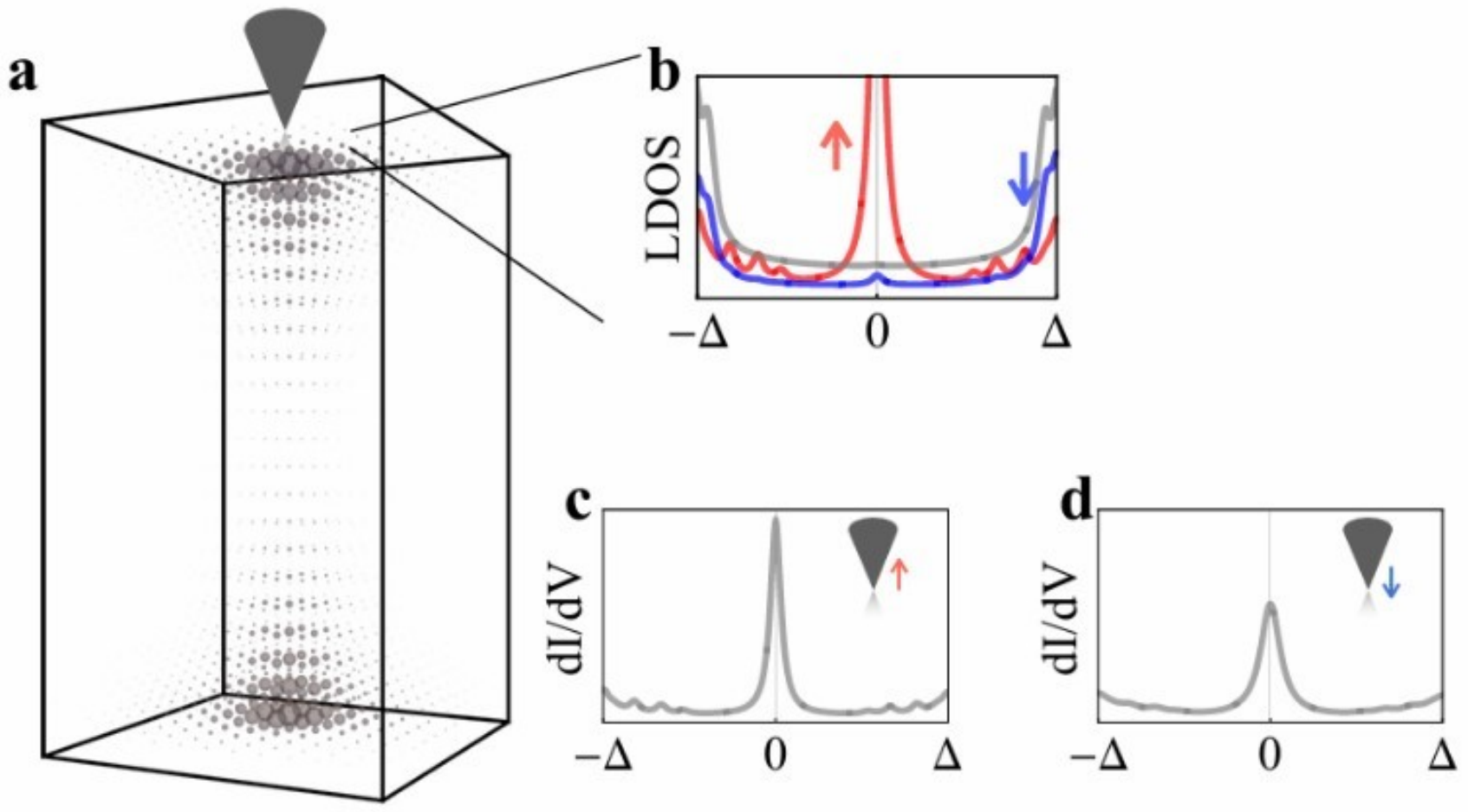

**Extended Data Fig. 10 Model illustration of Majorana spin-polarization in a vortex core. a**, Wavefunction distribution of MZM in a vortex of a topological insulator proximitized by an *s*-wave superconductor. **b**, Spin-resolved local density of states at the vortex center for the spin-up (red), spin-down (blue) components, together with the local density of states far from the vortex center (gray). **c**, Differential conductance measured by a spin-up-polarized tip. **d**, Differential conductance measured by a spin-down-polarized tip.

## Data availability

All data are available upon request. Source data are provided with this paper.

## Methods-only references:

54 Cavallini, M. & Biscarini, F. Electrochemically etched nickel tips for spin polarized scanning tunneling microscopy. *Rev. Sci. Instrum.* **71**, 4457-4460 (2000).

55 Ceballos, S. F., Mariotto, G., Murphy, S. & Shvets, I. V. Fabrication of magnetic STM probes and their application to studies of the $Fe_3O_4(001)$ surface. *Surf. Sci.* **523**, 131-140 (2003).

56 Schlenhoff, A., Krause, S., Herzog, G. & Wiesendanger, R. Bulk Cr tips with full spatial magnetic sensitivity for spin-polarized scanning tunneling microscopy. *Appl. Phys. Lett.* **97**, 083104 (2010).

57 Enayat, M. et al. Real-space imaging of the atomic-scale magnetic structure of Fe1+yTe. *Science* **345**, 653 (2014).

58 Kresse, G. & Furthmüller, J. Efficient iterative schemes for ab initio total-energy calculations using a plane-wave basis set, *Phys. Rev. B* **54**, 11169 (1996).

59 Perdew, J. P., Burke, K. & Ernzerhof, M. Generalized gradient approximation made simple, *Phys. Rev. Lett.* **77**, 3865 (1996).

60 Vanderbilt, D. Soft self-consistent pseudopotentials in a generalized eigenvalue formalism, *Phys. Rev. B* **41**, 7892 (1990).

61 Mascot, E. et al. Topological surface superconductivity in $FeSe_{0.45}Te_{0.55}$. *Commun. Phys.* 5**,** 188 (2022).